%% file: main.tex
\pdfoutput=1
\documentclass{lovartreport}

\input{preamble}

\title{\texorpdfstring{%
\resizebox{\textwidth}{!}{%
\raisebox{-0.14\height}{\includegraphics[height=0.95em]{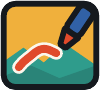}}%
\hspace{0.32em}VPEBench: The Image Plane Is an Instruction Surface for Image Editing%
}%
}{VPEBench: The Image Plane Is an Instruction Surface for Image Editing}}
\author{\mbox{Yubin Jing\textsuperscript{1,\,*,\,\ensuremath{\ddagger}}},\quad
  \mbox{Ziyang Zhang\textsuperscript{2,\,*,\,\ensuremath{\ddagger}}},\quad
  \mbox{Yuyao Li\textsuperscript{3,\,*}},\quad
  \mbox{Tianyu Lao\textsuperscript{4}},\\
  \mbox{Zhaohui Xiong\textsuperscript{4}},\quad
  \mbox{Haofan Wang\textsuperscript{4}},\quad
  \mbox{Yichen Gong\textsuperscript{4,\,\ensuremath{\dagger}}}}
\reportbrand{Lovart}{Research}
\reporttype{TECHNICAL REPORT}
\reportnumber{01}
\reportversion{}
\reportshorttitle{VPEBench}
\reportauthorlayout{wide}
\reportauthornote{%
  \textsuperscript{1}Georgia Institute of Technology\quad
  \textsuperscript{2}Peking University\quad
  \textsuperscript{3}Tsinghua University\quad
  \textsuperscript{4}Lovart AI\\
  \textsuperscript{\ensuremath{\ddagger}}Equal contribution\quad
  \textsuperscript{*}Work done during an internship at Lovart AI\quad
  \textsuperscript{\ensuremath{\dagger}}Corresponding author}
\reportabstractstyle{flat}
\reportmascot{}
\reportpartners{%
  \partnerwordmark[trim=21bp 8bp 21bp 8bp,clip]{31mm}{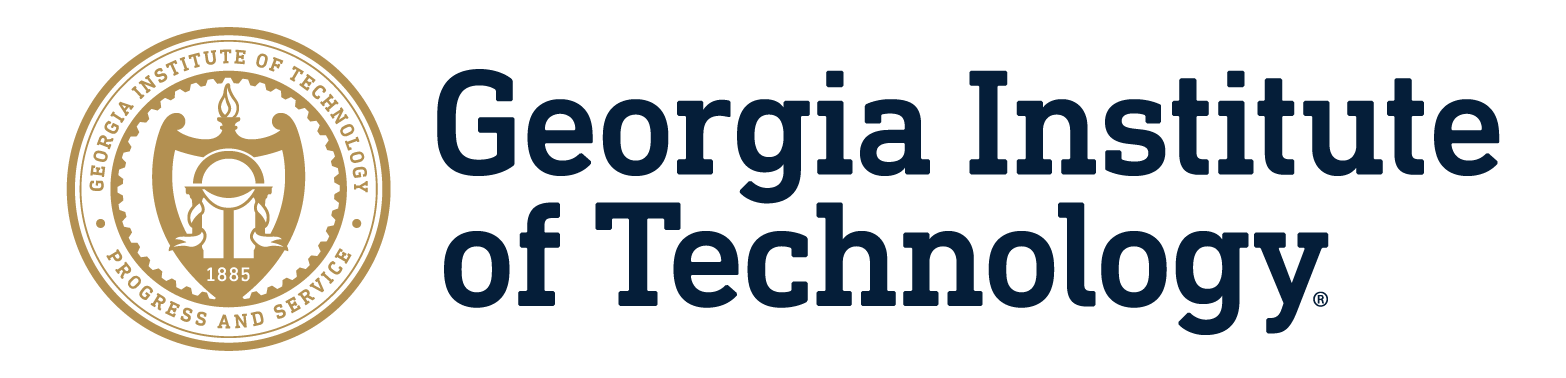}\hfill
  \partnerwordmark{28mm}{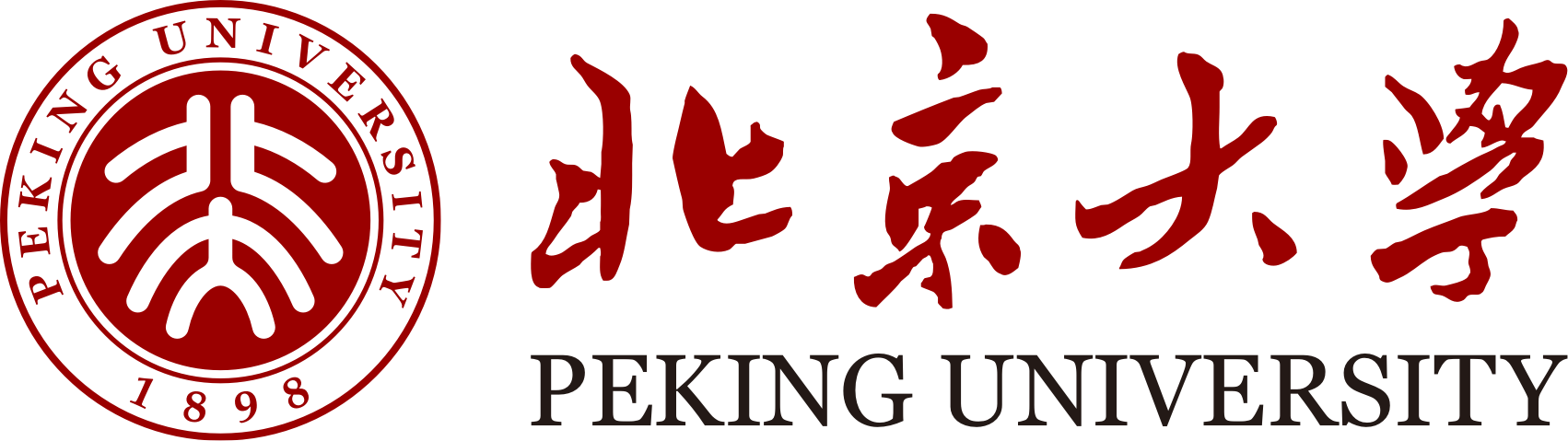}\hfill
  \partnerwordmark[trim=228bp 142bp 275bp 151bp,clip]{25mm}{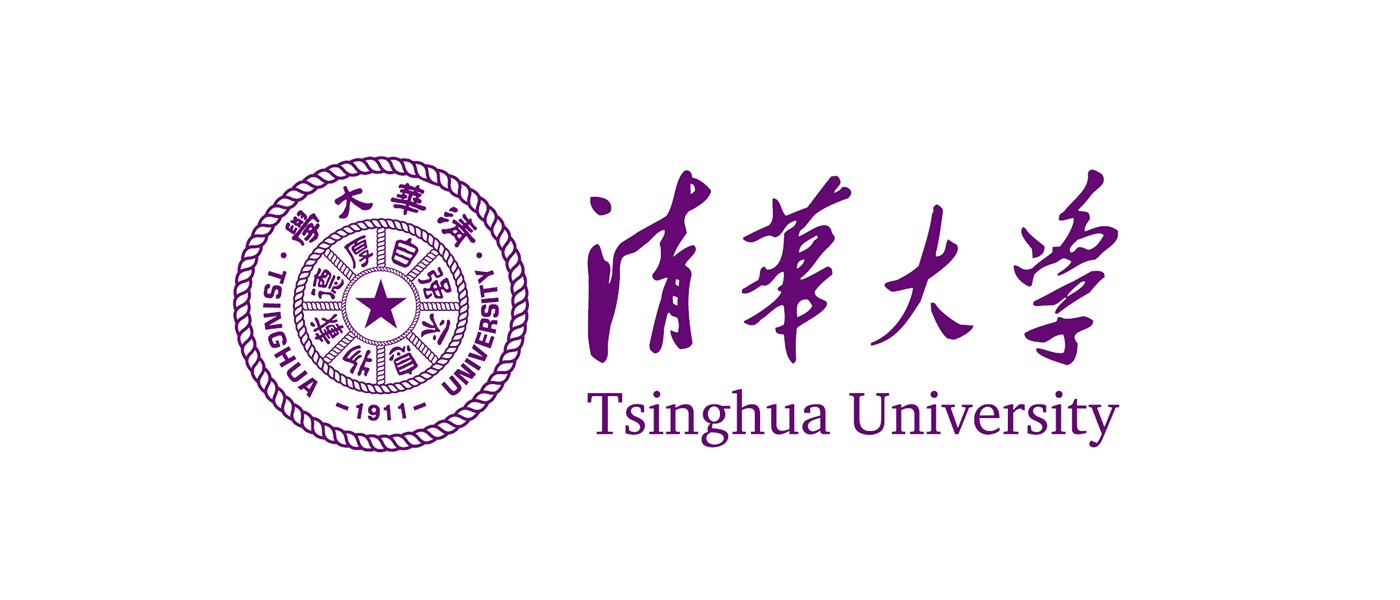}}
\date{December 2026}
\reportlinks{\href{https://github.com/Dwell-Jing/vpebench}{github.com/Dwell-Jing/vpebench}\quad\textbar\quad \href{https://huggingface.co/datasets/Whalesjyb/VPEBench}{huggingface.co/datasets/Whalesjyb/VPEBench}\quad\textbar\quad \href{https://www.lovart.ai}{lovart.ai}}
\hypersetup{pdftitle={VPEBench: The Image Plane Is an Instruction Surface for Image Editing},
  pdfauthor={Yubin Jing, Ziyang Zhang, Yuyao Li, Tianyu Lao, Zhaohui Xiong, Haofan Wang, Yichen Gong}}

\begin{document}
\maketitle

\begin{abstract}
A single text instruction can be carried out in many ways, and a mark drawn directly on the image can specify the intended edit.
For marked inputs, the model must use the visual prompt as an instruction without preserving the mark as scene content.
Existing benchmarks often cover a narrow range of visual prompts and edits, and their metrics do not always distinguish between different failures.
We introduce VPEBench with $742$ cases across $17$ tasks.
Each case pairs source and target images with a text query and visual prompts such as marks or references.
A calibrated vision-language model (VLM) judge scores \nE{} image editing models on $5$ diagnostic axes.
Seedream~5.0~Pro leads with a mean score of $3.16$ out of $4$.
Mark erasure varies most across models, while performing the change is the shared bottleneck.
We propose \textbf{MarkCheck}, a multi-round repair harness that inspects edited images and retries with targeted feedback only when a check fails.
On a benchmark subset, one round of MarkCheck improves the overall scores of the original $10$ models by $0.15$ to $1.43$ points.
\end{abstract}

\begin{center}
  \includegraphics[width=0.92\linewidth,pagebox=cropbox,clip]{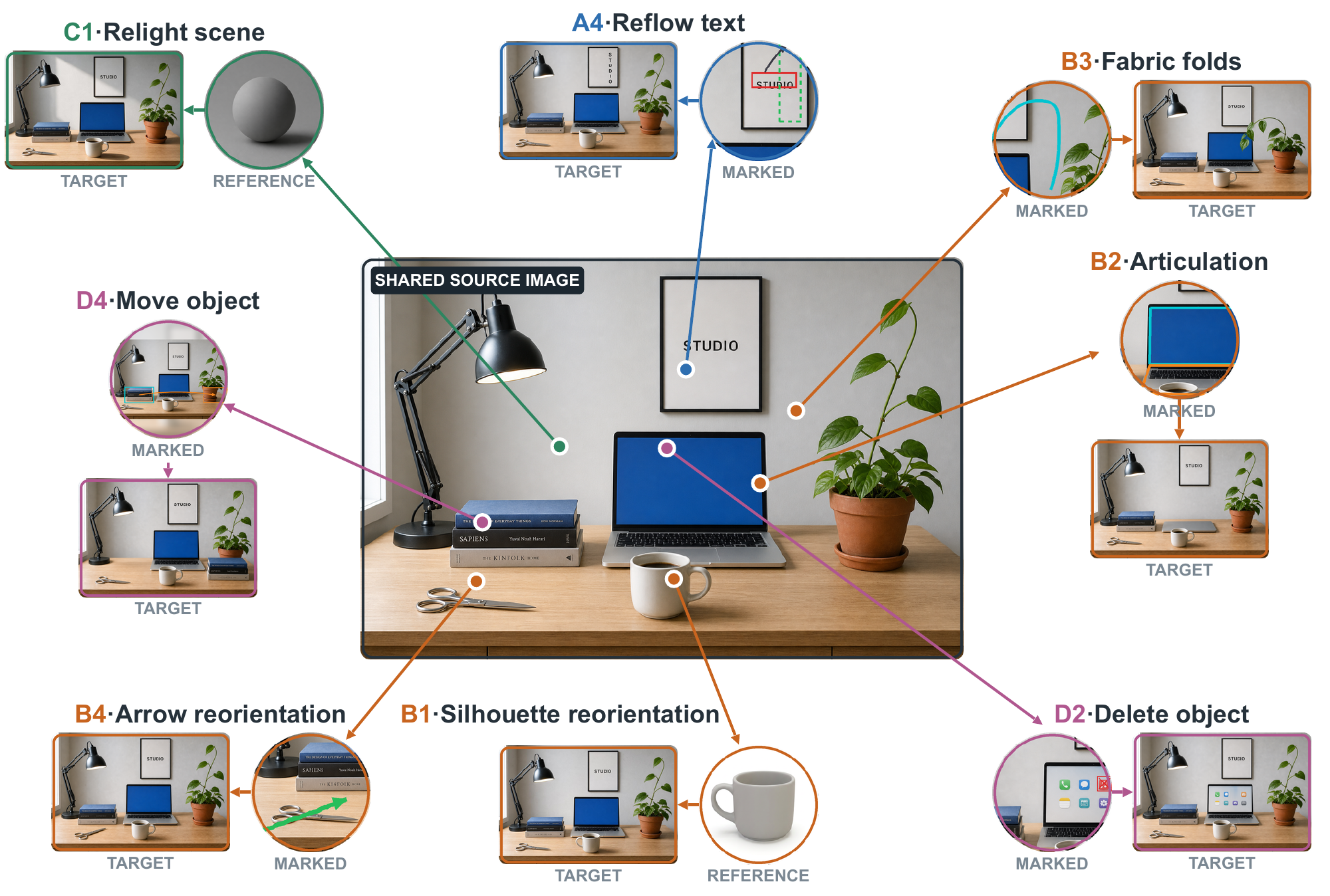}
  \captionof{figure}{Eight examples show visual prompts and target edits for the same source image.
  Blue denotes text editing, orange object form, green scene illumination,
  and purple object content and position. This is not a released benchmark case.}
  \label{fig:vpbench_teaser}
\end{center}

\clearpage
\begingroup
\setlength{\parskip}{0pt}
\reportcontents
\endgroup

\twocolumn

\input{sections/01-introduction}
\input{sections/02-related-work}
\input{sections/03-vpebench}
\input{sections/04-experiments}
\input{sections/05-discussion}
\input{sections/06-conclusion}

\phantomsection
\addcontentsline{toc}{section}{References}
\renewcommand{\bibfont}{\footnotesize}
\setlength{\bibsep}{2pt plus 1pt}
\bibliographystyle{ieeenat_fullname}
\bibliography{references}

\clearpage
\appendix
\input{sections/07-appendix}
\end{document}

%% file: sections/01-introduction.tex
\section{Introduction}
\label{sec:intro}

Flow matching and diffusion transformers have advanced high-resolution image synthesis and editing~\cite{lipman2023flowmatching,liu2023rectifiedflow,peebles2023dit,esser2024sd3}, and instruction-based editors~\cite{brooks2023instructpix2pix,sheynin2024emuedit,liu2025step1xedit,wu2025qwenimage,bfl2025flux2} increasingly let users mark directly on images.
Seedream~5.0~Pro (Seed5-Pro)~\cite{bytedance2026seedream5} is presented as an interactive editor that responds to a selection, point, lasso, or box.
Nano Banana Pro~\cite{google2026nanobananapro} advertises localized editing in which users can select and transform any part of an image.

Text can name an operation without fully specifying it. For example, ``move the object'' leaves the destination unspecified, ``bend the stem'' leaves the target curve open, and ``change the lighting'' does not define a three-dimensional light configuration.
Users supply these variables by pointing, enclosing, crossing out, drawing arrows or curves, arranging references, or showing a target appearance.
We call such an input a \emph{visual prompt}, and the resulting interaction \textbf{visual prompt editing}. The image is both the object being edited and the instruction surface.
For marked inputs, the visual instruction must influence the edit without becoming part of the edited scene.

Existing methods and benchmarks often focus on adding, removing, replacing, or dragging objects~\cite{pan2023draggan,zhang2026vibe,xie2026tvedit,ji2026scribbleedit}. Among the prior benchmarks in Table~\ref{tab:benchmark_comparison}, VIBE alone covers visually guided relighting, and none combines text editing with object form or relighting.
We focus on the edit variables a user must specify visually, alongside the requested operation.
Some evaluations include mark removal within broader content-consistency criteria~\cite{yi2026flowinone}. Separating it from edit execution and content preservation makes the unmet requirement visible.

We therefore ask whether current image editing models can \emph{read the visual prompt, perform the change it specifies, and remove any overlaid marks}.

We introduce the \textbf{Visual Prompt Editing Benchmark} ({VPEBench}).
Each case comprises a source image, an accepted target, a short textual query, and a visual prompt. The query and visual prompt jointly specify the edit, with the visual prompt supplying variables such as a region, path, orientation, or lighting configuration.
VPEBench contains $742$ human-reviewed cases spanning $17$ tasks and $11$ visual-prompt forms. Figure~\ref{fig:vpbench_teaser} illustrates its $4$ task families of \textbf{Text editing}, \textbf{Object form}, \textbf{Scene illumination}, and \textbf{Object content and position}.
Rather than collapsing editing performance into a single similarity score, VPEBench reports $5$ diagnostic axes of \textbf{Locate}, \textbf{Execute}, \textbf{Clean}, \textbf{Consist}, and \textbf{Quality}.
We score with a task-aware VLM judge calibrated against blinded human annotations.

We benchmark \nE{} image editing models, both proprietary and open-weight.
Models differ most in erasing the mark. Clean ranges from $0.68$ to $3.89$ of $4$, so a model that carries out the request may still return an image with the mark in it.
Performing the change is the shared bottleneck. Execute has the lowest mean ($2.22$) and ceiling ($2.93$) of the $5$ axes.

On this diagnosis we build \textbf{MarkCheck}, whose VLM verifier grades the edited image on the same axes and returns a repair note for regeneration.
One repair round improves overall scores for all $10$ tested models on a confirmatory sample, by $0.15$ to $1.43$ points. For $3$ proprietary models, gains excluding Clean do not remain significant after correction.
With the same $10$ models, we also test the dual-image presentation used by other benchmarks~\cite{zhang2026vibe,yi2026flowinone,xia2025dreamomni3}. Adding the clean source to the marked input lowers the content score, the mean of the $4$ axes excluding Clean, by $0.144$.

Our main contributions are as follows.
\begin{itemize}
    \item We build \textbf{VPEBench} for visual prompt editing, with a target-first synthesis pipeline for most cases and task-specific evaluation along $5$ diagnostic axes.
    \item We distinguish edit execution from mark erasure across models and input presentations, revealing different strengths and trade-offs.
    \item We propose \textbf{MarkCheck} to turn output-level diagnoses into target-free corrective feedback and assess repair gains on each editing criterion.
\end{itemize}

%% file: sections/02-related-work.tex

\begin{table*}[t]
    \centering
    \caption{A checkmark indicates a task that edits a source image and uses a
    visual cue to specify an edit variable. A cross means no such task is
    reported in that family. Family~C counts relighting only. The top three
    rows use text-only prompts. Groups and sizes follow each benchmark's
    reporting units. \emph{Target} records the availability of benchmark targets,
    excluding input references and the outputs being scored. NR means target
    availability was not established. Our change gate is separate from VLM
    scoring. \emph{Auto/human} records quantitative comparisons with human
    judgments at the sample or model level. A dash means none is reported.}
    \label{tab:benchmark_comparison}
    \footnotesize
    \setlength{\tabcolsep}{2.5pt}
    \begin{tabularx}{\textwidth}{@{}l
        >{\centering\arraybackslash}X
        >{\centering\arraybackslash}X
        >{\centering\arraybackslash}X
        >{\centering\arraybackslash}X
        c c c c@{}}
        \reporttoprule
        \textbf{Benchmark}
        & \multicolumn{4}{c}{\textbf{Visual-prompt task coverage}}
        & \shortstack[c]{\textbf{Groups/}\\\textbf{Size}}
        & \multicolumn{3}{c}{\textbf{Evaluation protocol}} \\
        \cmidrule(lr){2-5}\cmidrule(l){7-9}
        & \shortstack[c]{\textbf{A}\\{\scriptsize Text}\\{\scriptsize editing}}
        & \shortstack[c]{\textbf{B}\\{\scriptsize Object}\\{\scriptsize form}}
        & \shortstack[c]{\textbf{C}\\{\scriptsize Scene}\\{\scriptsize illumination}}
        & \shortstack[c]{\textbf{D}\\{\scriptsize Object content}\\{\scriptsize \& position}}
        &
        & \textbf{Target}
        & \textbf{Auto eval.}
    & \shortstack[c]{\textbf{Auto/human}\\\textbf{comparison}} \\
        \midrule
        I2EBench~\cite{ma2024i2ebench}
        & \(\times\) & \(\times\) & \(\times\) & \(\times\)
        & 16/2,000+
        & Some
        & Metrics + VLM
        & \(\checkmark\) \\

        Complex-Edit~\cite{complexedit}
        & \(\times\) & \(\times\) & \(\times\) & \(\times\)
        & 24/\(1{,}062\!\times\!8\)
        & None
        & VLM
        & \(\checkmark\) \\
        ImgEdit-Bench~\cite{ye2025imgedit}
        & \(\times\) & \(\times\) & \(\times\) & \(\times\)
        & 14/811
        & None
        & VLM + detector
        & \(\checkmark\) \\
        \midrule
        ICE-Bench~\cite{icebench}
        & \(\checkmark\) & \(\times\) & \(\times\) & \(\checkmark\)
        & 31/6,538
        & NR
        & Metrics + VLM
        & --- \\

        Edit-Compass~\cite{bai2026editcompass}
        & \(\times\) & \(\checkmark\) & \(\times\) & \(\checkmark\)
        & 36/2,388
        & Some
        & VLM
        & \(\checkmark\) \\

        FineEdit-Bench~\cite{xu2026fineedit}
        & \(\checkmark\) & \(\times\) & \(\times\) & \(\checkmark\)
        & 3/1,000
        & All
        & Metrics + VLM
        & --- \\

        DreamOmni3~\cite{xia2025dreamomni3}
        & \(\times\) & \(\times\) & \(\times\) & \(\checkmark\)
        & 7/224
        & NR
        & Metrics + VLM
        & \(\checkmark\) \\

        RealDrag~\cite{zafarani2025realdrag}
        & \(\times\) & \(\checkmark\) & \(\times\) & \(\checkmark\)
        & 5/415
        & All
        & Metrics
        & --- \\

        Inter-Edit~\cite{liu2026interedit}
        & \(\checkmark\) & \(\times\) & \(\times\) & \(\checkmark\)
        & 5/6,250
        & All
        & Metrics + VLM
        & \(\checkmark\) \\

        TV-Edit-Bench~\cite{xie2026tvedit}
        & \(\times\) & \(\checkmark\) & \(\times\) & \(\checkmark\)
        & 2/120
        & All
        & Metrics + VLM
        & --- \\

        VIBE~\cite{zhang2026vibe}
        & \(\times\) & \(\checkmark\) & \(\checkmark\) & \(\checkmark\)
        & 10/1,034
        & Some
        & VLM
        & \(\checkmark\) \\

        FlowInOne VP-Bench~\cite{yi2026flowinone}
        & \(\times\) & \(\checkmark\) & \(\times\) & \(\checkmark\)
        & 8/1,060
        & All
        & Metrics + VLM
        & \(\checkmark\) \\

        \reporthighlight
        \textbf{VPEBench (ours)}
        & \(\mathbf{\checkmark}\) & \(\mathbf{\checkmark}\)
        & \(\mathbf{\checkmark}\) & \(\mathbf{\checkmark}\)
        & \textbf{17/742}
        & \textbf{All}
        & \textbf{VLM + gate}
        & \(\mathbf{\checkmark}\) \\
        \bottomrule
    \end{tabularx}
\end{table*}

\section{Related Work}
\label{sec:related}

\paragraph{Image generation and editing models.}
Text-to-image models built the foundation for producing an image from a written instruction~\cite{rombach2022ldm}.
InstructPix2Pix extended text conditioning to editing by learning to modify an image according to a written instruction~\cite{brooks2023instructpix2pix}.
Subsequent instruction-based frameworks broaden the supported editing operations~\cite{sheynin2024emuedit,yu2025anyedit}, while models such as FLUX.2 and OmniGen2 support generation, editing, and reference-conditioned synthesis within a shared model~\cite{bfl2025flux2,wu2025omnigen2}.

\paragraph{Benchmarks for image editing.}
Existing benchmarks differ in which aspect of image editing they target.
I2EBench spans 16 dimensions, half semantic edits and half image restoration, while I2I-Bench covers both single- and multi-image tasks with task-specific quality dimensions~\cite{ma2024i2ebench,wang2026i2ibench}.
Complex-Edit composes atomic edits into instructions of increasing complexity, ImgEdit-Bench adds a harder single-turn suite and a multi-turn suite, and Omni IIE Bench contrasts low- and high-semantic-scale edits across single- and multi-turn settings~\cite{complexedit,ye2025imgedit,yang2026omniIIE}.
RISE-Bench and KRIS-Bench instead emphasize the reasoning and knowledge needed to infer the requested transformation~\cite{risebench,krisbench}.

\paragraph{Visual prompts and diagnostic evaluation.}
Table~\ref{tab:benchmark_comparison} compares visual-prompt coverage and evaluation across image editing benchmarks.
ICE-Bench and Edit-Compass include visual guidance in subsets of broader evaluation suites~\cite{icebench,bai2026editcompass}.
Inter-Edit, FineEdit-Bench, RealDrag, and TV-Edit-Bench each build on one narrow family of marks, such as a coarse mask, a box, or drags and points~\cite{liu2026interedit,xu2026fineedit,zafarani2025realdrag,xie2026tvedit}. VIBE, DreamOmni3, and FlowInOne's VP-Bench widen the set~\cite{zhang2026vibe,xia2025dreamomni3,yi2026flowinone}.
FlowInOne includes mark removal within Content Consistency~\cite{yi2026flowinone}. VPEBench instead reports it separately from edit localization, execution, content preservation, and rendering quality. A low aggregate score does not reveal which editing requirement was unmet. Section~\ref{sec:results_harness} presents MarkCheck, a repair harness built on that diagnosis.

\begin{figure*}[t]
    \centering
    \includegraphics[width=\textwidth]{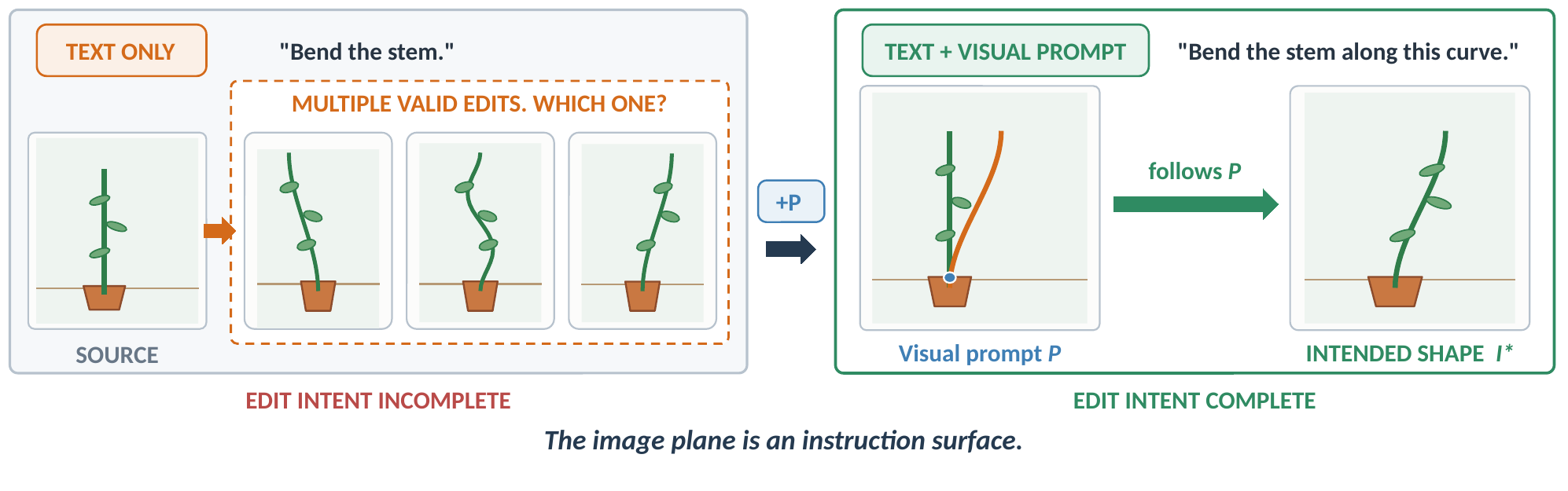}
    \caption{Several bends fit a text query that simply asks to bend the stem.
    The curve in visual prompt $P$ starts at the stem base and
    specifies the bend shown in target $I^*$.}
    \label{fig:vpbench_overview}
\end{figure*}

%% file: sections/03-vpebench.tex

\section{VPEBench}
\label{sec:vpbench}

\begin{figure*}[t]
    \centering
    \includegraphics[width=\textwidth]{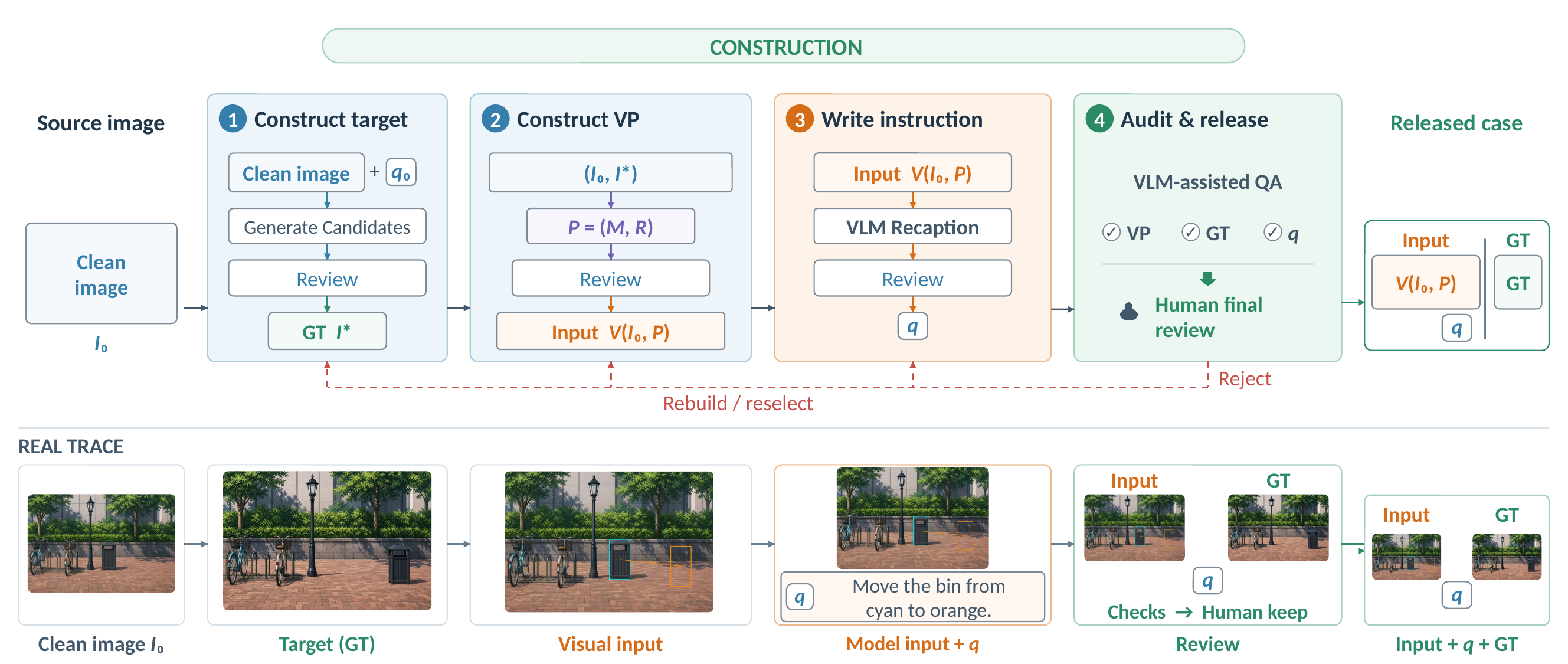}
    \caption{In the target-first route, $q_0$ guides target generation and
    $q$ accompanies the released visual prompt. The target, visual prompt,
    and query each receive VLM review before human review. The lower row
    traces these steps for D4 object movement.}
    \label{fig:vpbench_pipeline}
\end{figure*}

\subsection{Task Definition}
\label{sec:vpbench_definition}

VPEBench focuses on editing requests that a short textual query cannot pin down.
The query and visual prompt jointly specify the edit.
In Figure~\ref{fig:vpbench_overview}, a curve supplies the target shape.
In A2, crossing out text both locates it and signals deletion.
Its $17$ tasks are designed around the edits a user would ask for on an image and the marks they would draw to ask for them. Some overlap with tasks in VIBE~\cite{zhang2026vibe} and other visual-prompt benchmarks. Among the benchmarks in Table~\ref{tab:benchmark_comparison}, VPEBench is the only one that covers all $4$ task families.
We keep a task only where the intended outcome depends on a concrete variable, such as an edit region, anchor, path, extent, correspondence, articulation state, orientation, or lighting configuration.

Each case is a tuple
\begin{equation}
    e=(I_0,P,q,I^*), \qquad
    \hat I=f\bigl(\mathcal{V}(I_0,P),q\bigr),
    \label{eq:task_definition}
\end{equation}
where $I_0$ is a clean source image, $q$ is a short textual query, and $I^*$ is the accepted target.
The visual prompt $P=(M,\mathbf{R})$ packages an optional mark layer $M$ and ordered optional references $\mathbf{R}=(R_1,\ldots,R_k)$. Rendering the marks on the source gives the model-facing image $I_P=\operatorname{Render}(I_0,M)$, so that $\mathcal{V}(I_0,P)=(I_P,R_1,\ldots,R_k)$.
We send one source image $I_P$, marked when applicable and otherwise clean ($I_P=I_0$), followed by any references. D6 uses both marks and references.
Other benchmarks add the clean source $I_0$ alongside the marked input~\cite{zhang2026vibe,yi2026flowinone,xia2025dreamomni3}, a dual-image presentation that Section~\ref{sec:results_necessity} compares with ours.
The model under test $f$ produces $\hat I$ from $(\mathcal{V}(I_0,P),q)$ alone. We withhold the target $I^*$ and use it only to score $\hat I$.

\subsection{Benchmark Construction}
\label{sec:vpbench_construction}

\paragraph{Construction.}
Figure~\ref{fig:vpbench_pipeline} shows the target-first route used for most cases.
A generated edit can look plausible without matching a pre-drawn mark.
If a moved object stops short of a pre-drawn destination box, the box
and the target specify different edits. Selecting the target first lets
us draw the box around the object's realized position instead.
As described in Appendix~\ref{app:construction}, we generate $713$ of the $742$ clean source images $I_0$ with GPT-Image-2~\cite{openai2026gptimage2} and take the rest from COCO~\cite{lin2014coco} and MegaStyle~\cite{gao2026megastyle}.
For text-guided synthesis, an image editor generates target candidates from $I_0$ and a supplied instruction $q_0$.
Before drawing any marks, we reject candidates that leave the edit
incomplete, change unrelated content, or yield a change that the task's
visual-prompt form cannot express.

\paragraph{Aligning prompts with targets.}
In the D4 trace, the object's positions in the source and retained target
determine the two boxes and arrow. We draw them on the clean source without
pasting pixels from the target. References remain separate images. In D6,
they specify what to insert while boxes specify where it goes.
B2 uses the same target-first logic for articulation. The region
identifies which part moves, and the arc specifies how far it turns.
We derive the arc from the change in pose rather than pick an angle
that the target may not realize.
B1 instead selects paired views from a product spin, and C1 selects a
lighting reference before generating the target.

\paragraph{Writing the query.}
Once the visual prompt is fixed, the evaluation query $q$ states the
operation and any information the visual prompt does not carry. For
example, in A1 the box gives the placement, while the query supplies
the text to insert. The editor receives $q$ with the visual inputs, not
the instruction used to generate the target.

\paragraph{Quality control.}
Kimi-K2.5~\cite{moonshot2026kimik25} reviews the target, visual prompt, and query as each is constructed.
At final review, we check by hand that the visual
prompt and query jointly specify the target edit, that unrelated content
is preserved, and that the target contains no marks. We also check for
duplicates and invalid image files. We replace a rejected target or redraw
a misaligned mark on the clean source, then review the assembled case
again. The target becomes the accepted target $I^*$ only after the
assembled case passes this review.

\begin{figure}[t]
    \centering
    \includegraphics[width=0.75\columnwidth,trim=20bp 20bp 20bp 20bp,clip]{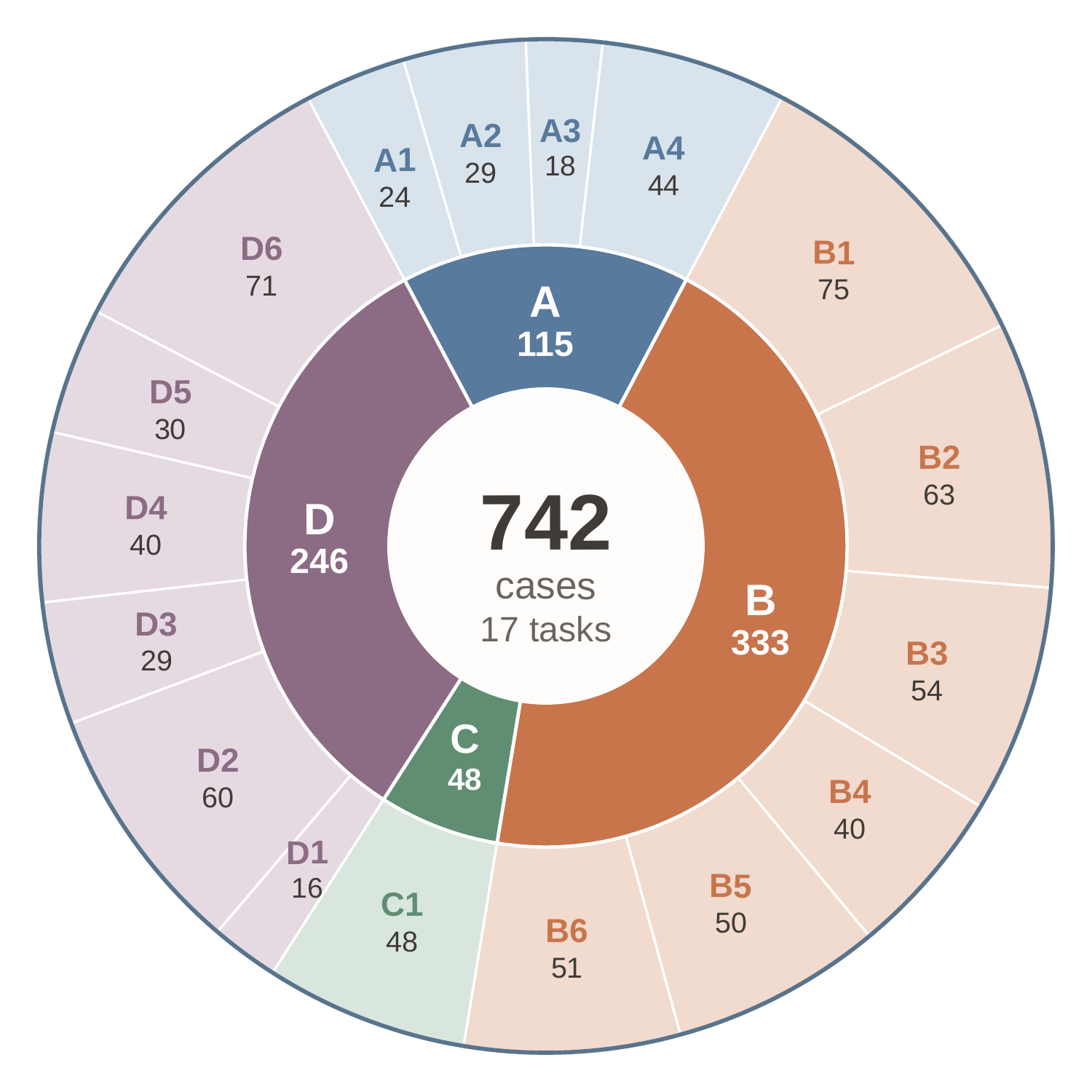}
    \caption{The inner ring groups the $742$ cases by task family, and the
    outer ring shows the tasks within each family. Segment labels give case counts.}
    \label{fig:vpbench_composition}
\end{figure}

\paragraph{Composition.}
Figure~\ref{fig:vpbench_composition} groups the $17$ tasks into $4$ families by what the edit changes rather than by its operation. These are \textbf{Text editing}~(A), \textbf{Object form}~(B), \textbf{Scene illumination}~(C), and \textbf{Object content and position}~(D).
Family~A tests typography-aware localized editing.
Family~B covers rigid reorientation (B1,~B4), articulation (B2), and non-rigid deformation (B3,~B5,~B6).
Family~C holds a single task, in which a local visual reference fixes the lighting.
Family~D covers localized object addition, deletion, replacement, movement, resizing, and multi-reference fill.
Figure~\ref{fig:app_task_atlas} illustrates all $17$ tasks, and Table~\ref{tab:app_prompt_forms} lists their visual-prompt forms.

\subsection{Evaluation Protocol}
\label{sec:vpbench_evaluation}

\paragraph{Diagnostic axes.}
Visual prompt editing can fail even when the edited image is plausible. A model may modify the wrong object, perform the wrong change, leave the mark behind, or alter unrelated content.
We therefore separate editing success into $5$ axes, each judged on a three-level rubric ($0$, $1$, or $2$) that we convert to a $0$--$4$ score below.

\begin{itemize}
    \item \textbf{Locate} measures whether the edit lands on the object or region the mark designates. For prompts with a source and destination it concerns the source object. Reaching the destination belongs to Execute.
    \item \textbf{Execute} measures whether the requested change was carried out at all, and in the right direction and to the right extent, against the accepted target.
    \item \textbf{Clean} checks every input mark for remnants in the edited image, and the worst remnant sets the level.
    \item \textbf{Consist} measures whether content the request did not ask to change is preserved. The criterion is perceptual preservation, not pixel identity.
    \item \textbf{Quality} evaluates the edited image for rendering defects, independently of whether the instruction was followed. Legible text with the wrong wording therefore scores high here and low on Execute.
\end{itemize}

\paragraph{Judge-based scoring.}
We score with Kimi-K3~\cite{moonshot2026kimik3} as the VLM judge. Each task has its own system prompt and Execute rule, which add clauses specific to that task to a shared definition of the $5$ axes.
For example, A1 checks whether added text fits the surrounding page,
whereas A3 checks whether replacement text preserves the original style.
For each case, the judge receives the query $q$, the ordered inputs $\mathcal{V}(I_0,P)$, the accepted target $I^*$, and the edited image $\hat I$.
We omit inapplicable axes rather than score them zero.
B1, for example, uses a silhouette reference without an overlay and is scored only on Execute and Quality.
For each applicable axis we require concrete visual observations and integer probability weights $(p_0,p_1,p_2)$ summing to 100 over the $3$ levels.
We convert each triplet to the expected rubric level and rescale it to $[0,4]$ as $2(p_1+2p_2)/100$.
We judge each edited image $3$ times and take the median of the $3$ converted scores as the final axis score $s_{i,a}$.
Appendix~\ref{app:judge_prompt} lists rubric boundaries, task-specific clauses, and active axes. Figure~\ref{fig:judge_prompt_excerpt} shows an excerpt of the D4 prompt. We release the full prompts with the benchmark.

\paragraph{Change detection.}
A model that returns its input almost unchanged still scores high on Consist and Quality without executing the edit. We therefore apply a change-ratio gate. We compute $c(X,I_P)$, how much of the image changed between the marked input and $X$, counting only pixels outside the marks so that erasing a mark does not register as an edit. We ask whether the edited image changes at least $5\%$ as much of the marked input as the target does.
\begin{equation}
    \mathrm{rel}_i=\frac{c(\hat I_i,I_{P,i})}{c(I^*_i,I_{P,i})},
    \qquad g_i=\mathbf{1}\!\left[\mathrm{rel}_i\ge0.05\right].
    \label{eq:change_gate}
\end{equation}
A case that fails the gate contributes zero to the model score, since $g_i$ multiplies the case score in Eq.~\eqref{eq:score_aggregation}. The gate rejects $223$ of the $13{,}356$ model-case pairs ($1.7\%$). Appendix~\ref{app:detector} examines its sensitivity on the original $10$ models.

\paragraph{Aggregation.}
For a fixed model $m$, the score on case $i$ combines the applicable axes $\mathcal{A}_i$ geometrically and applies the gate $g_i$. The model score averages all $N=742$ cases.
\begin{equation}
    S_{m,i}=g_i\left(\prod_{a\in\mathcal{A}_i}s_{i,a}\right)^{1/|\mathcal{A}_i|},
    \qquad S_m=\frac{1}{N}\sum_{i=1}^{N}S_{m,i}.
    \label{eq:score_aggregation}
\end{equation}
The geometric mean penalizes weak axes, so rendering quality cannot fully compensate for failed execution.
Since $S_m$ averages over all $742$ cases, tasks contribute in proportion to their size, which ranges from $16$ cases to $75$.

\paragraph{Human calibration.}
Three annotators independently scored $164$ edited images spanning all tasks and $8$ models, blinded to model identity and judge predictions.
As Appendix~\ref{app:human_agreement} reports, the judge achieves $70.9\%$ exact agreement and quadratic-weighted $\kappa=0.646$ against the adjudicated labels. It ranks the $8$ models in the same order as the human labels on the annotation set, with Kendall's $\tau=1.00$.
The prompt development described in Appendix~\ref{app:judge_prompt} used the same annotation set, so these figures measure in-sample fit.
Re-scoring the original $10$ models except GPT-I2.5 with Qwen3-VL-32B~\cite{qwen2025qwen3vl}, an open-weight judge from another family, changes only one adjacent pair in their ranking. Appendix~\ref{app:judge_choice} reports $\tau=0.944$.

%% file: sections/04-experiments.tex

\section{Experiments}
\label{sec:results}

\begin{table}[t]
    \centering
    \caption{Overall averages gated scores over all $742$ cases, with a zero
    for each missing output. The diagnostic columns instead average scores
    before gating and include only scored outputs for which that axis
    applies. Scores range from $0$ to $4$. Each group is sorted by Overall.
    Bold marks the top score per column.}
    \label{tab:vpbench_leaderboard}
    \footnotesize
    \renewcommand{\arraystretch}{1.06}
    \setlength{\tabcolsep}{1.5pt}
    \begin{tabular*}{\columnwidth}{@{\extracolsep{\fill}}lrrrrrr@{}}
        \reporttoprule
        \textbf{Model} & \textbf{Overall}
        & \textbf{Locate} & \textbf{Execute} & \textbf{Clean}
        & \textbf{Consist} & \textbf{Quality} \\
        \midrule
        \multicolumn{7}{@{}l}{\emph{Open-weight}} \\
        Qwen2.1  & 1.95 & 2.95 & 2.16 & 2.75 & 3.43 & 2.45 \\
        HY3      & 1.35 & 2.49 & 1.78 & 1.63 & 3.61 & 2.30 \\
        FLUX2-k  & 0.89 & 1.92 & 1.19 & 1.39 & 2.97 & 1.53 \\
        QIE-2511 & 0.66 & 2.36 & 1.54 & 0.72 & 2.83 & 1.76 \\
        FLUX3-k  & 0.65 & 2.29 & 1.60 & 0.68 & 3.58 & 1.87 \\
        HD-O1    & 0.62 & 1.66 & 0.98 & 0.76 & 2.48 & 1.21 \\
        \midrule
        \multicolumn{7}{@{}l}{\emph{Proprietary}} \\
        \reporthighlight
        \textbf{Seed5-Pro} & \textbf{3.16} & 3.47 & 2.84
        & \textbf{3.89} & \textbf{3.82} & \textbf{3.25} \\
        NB2.1     & 2.90 & 3.35 & 2.57 & 3.70 & 3.70 & 2.97 \\
        Seed5.5   & 2.80 & 3.24 & 2.76 & 3.88 & 3.61 & 3.09 \\
        GPT-I2.5  & 2.76 & 3.42 & 2.50 & 3.32 & 3.76 & 3.07 \\
        GPT-I2.6-S & 2.70 & \textbf{3.55} & \textbf{2.93} & 2.96 & 3.81 & 3.24 \\
        GPT-I2    & 2.65 & 3.36 & 2.43 & 3.37 & 3.79 & 3.00 \\
        NB2       & 2.43 & 3.08 & 2.18 & 3.37 & 3.61 & 2.72 \\
        Qwen3-Pro & 2.28 & 3.35 & 2.62 & 2.73 & 3.75 & 2.89 \\
        FLUX3-API & 2.27 & 3.46 & 2.68 & 2.97 & 3.77 & 3.05 \\
        GPT-I2.6-F & 2.19 & 3.32 & 2.57 & 2.38 & 3.69 & 2.99 \\
        Seed5     & 2.00 & 3.01 & 2.29 & 2.29 & 3.28 & 2.58 \\
        NBP       & 1.84 & 3.21 & 2.38 & 2.06 & 3.68 & 2.86 \\
        \bottomrule
    \end{tabular*}
\end{table}

\subsection{Experimental Setup}
\label{sec:results_setup}

\paragraph{Evaluated models.}
We evaluate $12$ proprietary and $6$ open-weight models. The proprietary models are Seedream~5.0~Pro (Seed5-Pro) and Seedream~5.0 (Seed5)~\cite{bytedance2026seedream5}, Seedream~5.5 (Seed5.5), GPT-Image-2 (GPT-I2)~\cite{openai2026gptimage2}, GPT-Image-2.5 (GPT-I2.5)~\cite{openai2026gptimage25}, GPT-Image-2.6 Sunburst (GPT-I2.6-S) and GPT-Image-2.6 Flare (GPT-I2.6-F), Nano Banana Pro (NBP)~\cite{google2026nanobananapro}, Nano Banana~2 (NB2)~\cite{google2026nanobanana2}, Nano Banana~2.1 (NB2.1), FLUX.3 Image API (FLUX3-API), and Qwen-Image-3.0-Pro (Qwen3-Pro). The open-weight models are FLUX.2-klein-9B (FLUX2-k)~\cite{bfl2025flux2}, Qwen-Image-Edit-2511 (QIE-2511)~\cite{wu2025qwenimage}, HunyuanImage-3-Instruct (HY3)~\cite{hunyuan2025hunyuanimage3}, HiDream-O1-Image (HD-O1)~\cite{cai2026hidreamo1}, Qwen-Image-2.1 (Qwen2.1), and FLUX~3 Klein (FLUX3-k). Table~\ref{tab:vpbench_leaderboard} uses these short names, and Appendix~\ref{app:repro} reports model sizes and inference settings.

\paragraph{Shared input protocol.}
Each model is asked for one edited image from the visual inputs
$\mathcal{V}(I_0,P)$ and query $q$ in Eq.~\eqref{eq:task_definition}. We use supported output sizes rather than impose a common resolution. We score every model on all $742$ cases. As detailed in Appendix~\ref{app:structural}, the $89$ pairs without an edited output count as zero.

\paragraph{Evaluation metrics.}
We follow the scoring of Section~\ref{sec:vpbench_evaluation} and report each
model's mean case score $S_m$, per-axis means of $s_{i,a}$ over applicable cases,
and mean case scores within each task.

\subsection{Overall Performance}
\label{sec:results_main}

Seed5-Pro leads at $3.16$ of $4$, followed by NB2.1 ($2.90$) and Seed5.5 ($2.80$). Qwen2.1 leads the open-weight group at $1.95$ and is the only open-weight model to outscore a proprietary model (NBP, $1.84$).

Seed5-Pro leads on $11$ of the $17$ tasks. GPT-I2.6-S ranks fifth overall but leads both Locate and Execute. On the original $10$ models, excluding $136$ cases with targets produced by evaluated models leaves the ranking unchanged. Appendix~\ref{app:provenance} reports the producer-specific effects.

Output size also affects the comparison between model generations.
Appendix~\ref{app:snapshot} reports a size-matched rerun on $564$ accepted cases.
In this rerun, GPT-I2.5 exceeds GPT-I2 by
$0.045$, with a $95\%$ confidence interval spanning zero
($[-0.064,+0.155]$). The leaderboard therefore
compares the evaluated configurations rather than isolating a generation effect.

\begin{figure}[t!]
    \centering
    \includegraphics[width=\columnwidth]{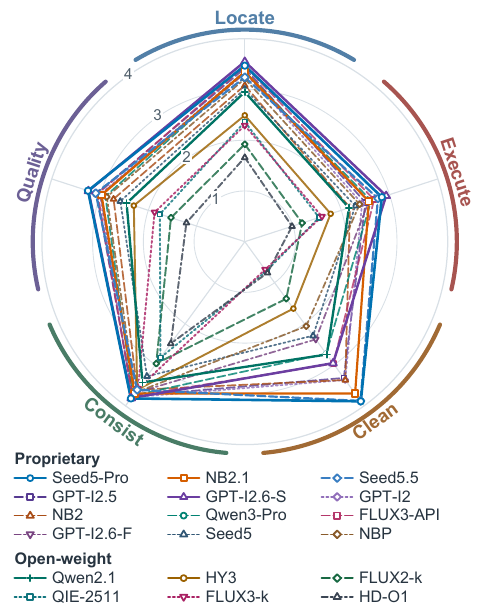}
    \caption{Each profile plots the $5$ pre-gate axis means for one of the
    \nE{} models on a shared linear scale from $0$ to $4$.
    Table~\ref{tab:vpbench_leaderboard} lists the values.}
    \label{fig:results_radar}
\end{figure}

\subsection{Diagnostic Axes}
\label{sec:results_diagnostics}

We compare the means and spread of the $5$ diagnostic axes across all \nE{} models.

\paragraph{Execute is the shared bottleneck.}
Execute has the lowest mean ($2.22$ of $4$) and ceiling ($2.93$). Every model scores higher on Locate than on Execute, so difficulty extends beyond selecting the intended region.

\paragraph{Execution and mark erasure reveal different strengths.}
NBP scores above NB2 on Execute ($2.38$ against $2.18$) yet more than
a point below it on Clean ($2.06$ against $3.37$). Better execution therefore does not imply better mark erasure.
Clean spans $0.68$--$3.89$, the widest range of the $5$ axes.
Section~\ref{sec:results_harness} tests whether MarkCheck improves both mark erasure and edit execution.

\paragraph{Consist scores highest and varies least.}
Consist has the highest mean ($3.51$) and the narrowest range
($2.48$--$3.82$). Most models preserve the content outside the edited region,
so this axis separates them least.

Figure~\ref{fig:results_radar} shows the individual model profiles behind these summaries.

\subsection{Task-Level Difficulty}
\label{sec:results_tasks}

Table~\ref{tab:task_difficulty} compares mean and best scores by task.

\begin{table}[t]
    \centering
    \caption{For each task, Mean averages the $0$--$4$ task scores of the
    \nE{} models, and Best is the highest of those scores. Rows are
    sorted by Mean. Gap is Best minus Mean before rounding.}
    \label{tab:task_difficulty}
    \footnotesize
    \renewcommand{\arraystretch}{1.02}
    \setlength{\tabcolsep}{4pt}
    \begin{tabular}{@{}lrrr@{}}
        \reporttoprule
        \textbf{Task} & \textbf{Mean} & \textbf{Best} & \textbf{Gap} \\
        \midrule
        \textbf{B3}~Fabric folds & 0.89 & 2.11 & 1.22 \\
        \textbf{A1}~Add text & 1.23 & 3.52 & 2.29 \\
        \textbf{B4}~Arrow reorientation & 1.58 & 2.98 & 1.40 \\
        \textbf{C1}~Relight scene & 1.72 & 2.37 & 0.65 \\
        \textbf{D5}~Scale object & 1.95 & 3.72 & 1.77 \\
        \textbf{B1}~Silhouette reorientation & 1.96 & 2.99 & 1.03 \\
        \textbf{D4}~Move object & 1.99 & 3.80 & 1.81 \\
        \textbf{B2}~Articulation & 2.07 & 3.47 & 1.40 \\
        \textbf{D6}~Multi-reference fill & 2.17 & 3.67 & 1.50 \\
        \textbf{B5}~Hair redirection & 2.18 & 3.55 & 1.37 \\
        \textbf{A4}~Reflow text & 2.18 & 3.64 & 1.46 \\
        \textbf{D2}~Delete object & 2.20 & 3.59 & 1.39 \\
        \textbf{B6}~Bend object & 2.32 & 3.54 & 1.22 \\
        \textbf{A3}~Replace text & 2.35 & 3.64 & 1.30 \\
        \textbf{D1}~Add object & 2.38 & 3.56 & 1.18 \\
        \textbf{A2}~Delete text & 2.52 & 3.49 & 0.97 \\
        \textbf{D3}~Replace object & 3.00 & 3.84 & 0.83 \\
        \bottomrule
    \end{tabular}
\end{table}

Fabric folding has the lowest mean ($0.89$) and best score ($2.11$). Text addition also has a low mean ($1.23$), but Seed5-Pro reaches $3.52$. Object replacement has the highest mean ($3.00$), above deletion ($2.20$) and multi-reference fill ($2.17$) in the same family. Similar mean scores can hide different best scores: silhouette reorientation and object movement have means of $1.96$ and $1.99$, but best scores of $2.99$ and $3.80$, while scene relighting has a higher mean than arrow reorientation ($1.72$ versus $1.58$) but a lower best score ($2.37$ versus $2.98$). On silhouette reorientation, GPT-I2.6-S and Seed5.5 are close at $2.99$ and $2.96$. These comparisons distinguish task-wide weakness from strengths held by a subset of models.

\subsection{Effect of Visual-Prompt Presentation}
\label{sec:results_necessity}
\label{sec:results_dualimage}

\begin{table}[t]
    \centering
    \caption{Adding the clean source before the marked image with explicit
    image roles, compared with the marked input alone on $536$--$619$ paired
    cases per model. Content is the dual-image mean of the $4$ axes excluding
    Clean ($0$--$4$ scale), and $\Delta$ is its change from the marked input
    alone, ordering the rows within each group. Clean $\Delta$ is listed last.
    Bold rows are equally weighted averages over models.}
    \label{tab:dual_ablation}
    \footnotesize
    \renewcommand{\arraystretch}{1.04}
    \setlength{\tabcolsep}{3pt}
    \begin{tabular*}{\columnwidth}{@{\extracolsep{\fill}}lrrr@{}}
        \reporttoprule
        & \multicolumn{2}{c}{\textbf{Content}} & \textbf{Clean} \\
        \cmidrule(lr){2-3}\cmidrule(l){4-4}
        \textbf{Model} & \textbf{Dual image} & $\boldsymbol{\Delta}$ & $\boldsymbol{\Delta}$ \\
        \midrule
        \multicolumn{4}{@{}l}{\emph{Open-weight}} \\
        HD-O1       & 0.890 & $-0.700$ & $-0.178$ \\
        QIE-2511    & 1.888 & $-0.297$ & $+0.053$ \\
        HY3         & 2.191 & $-0.257$ & $+1.092$ \\
        FLUX2-k     & 1.708 & $-0.139$ & $-0.179$ \\
        \cmidrule(r){1-4}
        \textbf{Open-weight average} & \textbf{1.669} & $\mathbf{-0.348}$ & $\mathbf{+0.197}$ \\
        \midrule
        \multicolumn{4}{@{}l}{\emph{Proprietary}} \\
        Seed5-Pro   & 3.149 & $-0.182$ & $+0.025$ \\
        Seed5       & 2.586 & $-0.168$ & $+0.689$ \\
        NBP         & 3.025 & $-0.003$ & $+1.178$ \\
        GPT-I2.5    & 3.206 & $+0.061$ & $+0.484$ \\
        NB2         & 2.984 & $+0.084$ & $+0.378$ \\
        GPT-I2      & 3.289 & $+0.159$ & $+0.522$ \\
        \cmidrule(r){1-4}
        \textbf{Proprietary average} & \textbf{3.040} & $\mathbf{-0.008}$ & $\mathbf{+0.546}$ \\
        \midrule
        \textbf{Overall} & \textbf{2.492} & $\mathbf{-0.144}$ & $\mathbf{+0.406}$ \\
        \bottomrule
    \end{tabular*}
\end{table}

On the original $10$ models, we compare the marked input alone with the dual-image presentation of
Section~\ref{sec:vpbench_definition}, where the clean source accompanies the marked
input, with both roles stated in the query. The $2$ arms share targets and
scoring on the $619$ marked cases, paired on $536$--$619$ outputs per model.
We average the $4$ axes excluding Clean as the content score, since only the
dual-image arm shows what is under the mark.

As shown in Table~\ref{tab:dual_ablation}, adding the clean source lowers mean content by $0.144$ while improving Clean
by $0.406$. The content loss concentrates in
open-weight models ($-0.348$), with HD-O1 showing the largest loss ($-0.700$), more than twice the next largest. The proprietary mean is nearly unchanged
($-0.008$), with $3$ models improving and $3$ declining. Adding the clean source improves mark erasure without improving the remaining criteria on average, reinforcing the need to report these aspects separately.
Appendix~\ref{app:presentation_details} compares this explicit-role arm with a control that leaves image roles implicit.

\subsection{Diagnosis-Guided Repair with MarkCheck}
\label{sec:results_harness}

\begin{center}
    \centering
    \captionsetup{type=figure}
    \includegraphics[width=\columnwidth]{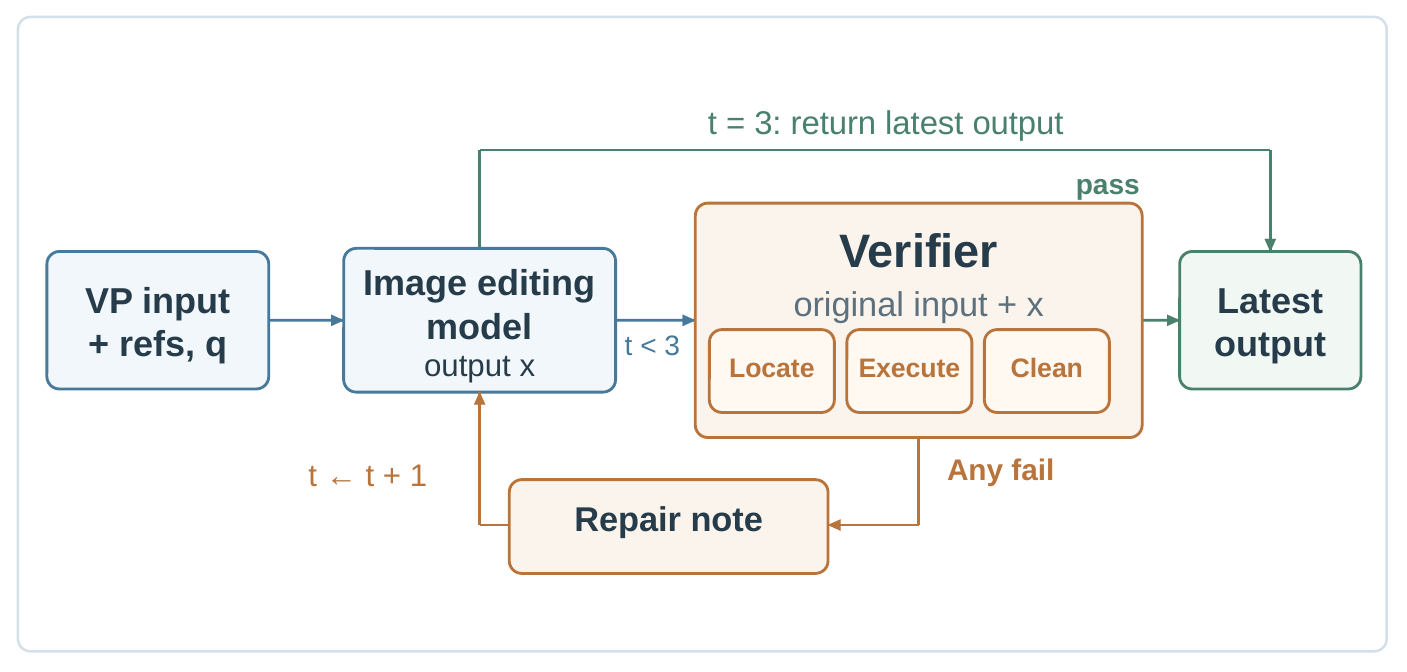}
    \caption{The verifier grades the latest edit on all $5$ axes.
    If Locate, Execute, or Clean fails and the verifier supplies a usable note,
    the editor retries from the original inputs with the note appended to $q$.}
    \label{fig:markcheck_loop}
\end{center}

\paragraph{The harness.}
\textbf{MarkCheck} tests whether the diagnoses of Section~\ref{sec:results_diagnostics} yield useful repair feedback. The Kimi-K3 verifier grades all $5$ axes from the original visual inputs, query $q$, and latest edited image, without the accepted target or task identifier. Only Locate, Execute, and Clean trigger repair. Appendix~\ref{app:human_agreement} shows that the other $2$ axes have the lowest human agreement with the judge. When a trigger check fails and the verifier supplies a usable note, the editing model generates a new image from the original visual inputs and query with the note appended. As Figure~\ref{fig:markcheck_loop} shows, the loop returns the latest edit when the trigger checks pass or after $3$ repairs. It also stops without usable feedback. Under the protocol in Appendix~\ref{app:harness_setup}, each round costs one verifier call plus one generation if repair is triggered.

\paragraph{Setup.}
We test MarkCheck only on the original $10$ of the \nE{} leaderboard models. We use a preregistered stratified sample of $100$ cases and the group-specific repair checks in Appendix~\ref{app:harness_setup}. We score outputs in one round with the frozen judge and prompts. The prespecified contrasts in Appendix~\ref{app:registered} include QIE-2511's padded-query control. Table~\ref{tab:harness_saturation} reports one repair round, while Appendix~\ref{app:loop} examines up to $3$.

\begin{table}[t]
    \centering
    \caption{Mean scores ($0$--$4$) with and without MarkCheck on
    $78$--$100$ paired cases per model. MarkCheck allows one repair and
    keeps unflagged outputs unchanged.
    $\Delta$ uses all $5$ axes, and $\Delta_{4}$ excludes Clean.
    A $\dagger$ marks a $\Delta_{4}$ that is not significant after correction
    on flagged pairs.
    Bold marks the largest gains. Output sizes match within each row.}
    \label{tab:harness_saturation}
    \footnotesize
    \renewcommand{\arraystretch}{1.04}
    \setlength{\tabcolsep}{3pt}
    \begin{tabular*}{\columnwidth}{@{\extracolsep{\fill}}lrrrr@{}}
        \reporttoprule
        \textbf{Model} & \textbf{Alone} & \textbf{+\,Harness}
        & $\boldsymbol{\Delta}$ & $\boldsymbol{\Delta}_{4}$ \\
        \midrule
        \multicolumn{5}{@{}l}{\emph{Open-weight}} \\
        HD-O1     & 0.774 & 1.579 & $+0.805$ & $+0.585$ \\
        FLUX2-k   & 0.967 & 1.882 & $+0.915$ & $+0.610$ \\
        HY3       & 1.205 & 2.491 & $+1.286$ & $+0.675$ \\
        QIE-2511  & 0.611 & 2.043 & $\mathbf{+1.432}$ & $\mathbf{+0.797}$ \\
        \midrule
        \multicolumn{5}{@{}l}{\emph{Proprietary}} \\
        Seed5-Pro & 3.049 & 3.195 & $+0.146$ & $+0.144$ \\
        NB2       & 2.467 & 2.728 & $+0.261$ & $+0.158^{\dagger}$ \\
        GPT-I2.5  & 2.600 & 3.145 & $+0.545$ & $+0.301^{\dagger}$ \\
        GPT-I2    & 2.597 & 3.255 & $+0.659$ & $+0.418$ \\
        Seed5     & 1.770 & 2.491 & $+0.722$ & $+0.115^{\dagger}$ \\
        NBP       & 1.844 & 2.779 & $+0.935$ & $+0.400$ \\
        \bottomrule
    \end{tabular*}
\end{table}

\paragraph{Gains and limits of the harness.}

Table~\ref{tab:harness_saturation} shows higher overall scores for all $10$ models. On
$3$ proprietary models, Seed5, GPT-I2.5, and NB2, the gain without Clean is positive but does not survive statistical correction. The
same column shows $+0.4$ or more on NBP and GPT-I2. Reading only the
$5$-axis column would therefore obscure whether gains extend beyond mark erasure.

On $88$ paired QIE-2511 cases scored without the change gate, MarkCheck reaches $2.046$ with two generations and one verifier call, compared with $0.673$ when the official score selects the better of two outputs from the original query.
Appendix~\ref{app:harness_controls} also shows that targeted feedback improves QIE-2511 on Clean and Execute relative to a generic cleanup query of similar length.
In Figure~\ref{fig:harness_qualitative}(c), MarkCheck removes the guide curves but fails to fold the fabric along them.

\paragraph{Additional repair rounds.}
Tables~\ref{tab:loop_closed} and~\ref{tab:loop} compare one repair with up to
$3$ within each model. Open-weight models use the confirmatory sample.
Proprietary models use paired cases outside it that triggered a first repair.
All $10$ overall point estimates rise. The gains meet the respective
significance thresholds for $6$ models overall and $4$ without Clean.
Appendix~\ref{app:loop} reports per-round results and where the loop stops.

%% file: sections/05-discussion.tex

\section{Discussion}
\label{sec:discussion}

\subsection{Limitations}
\label{sec:discussion_limitations}

VPEBench uses one accepted target per case and a fixed drawing convention
within each task. The target specifies the intended change for scoring but
does not enumerate every valid realization of the request. The leaderboard
measures one editing call per case, while MarkCheck retries with feedback on
the model's output. Neither setting measures how well an editor works with
a user who changes the instruction or redraws a prompt after seeing the result.
The dual-image and MarkCheck experiments preceded the addition of $8$ models
to the leaderboard and cover only the original $10$.

\subsection{Future Directions}
\label{sec:discussion_future}

The data synthesis pipeline of Section~\ref{sec:vpbench_construction} could be extended from benchmark curation to supervised training-data generation: each case provides ordered model-facing image inputs, a textual query, and an accepted target.
Such a training corpus should remain disjoint from VPEBench to avoid evaluation leakage, and its value should be tested through generalization to unseen tasks and prompt forms.
The benchmark could likewise move from single-call editing to multi-turn editing, in which a user inspects the edited image and supplies corrective visual prompts without undoing earlier edits; this setting would require measuring responsiveness, stability across successive edits, and interaction latency.

Video editing is a natural further extension. Instruction-guided video editing models are
already built by repurposing an image editing model~\cite{bai2026videoedit} or
by training one model on both~\cite{ju2025editverse}, and are evaluated
at scale~\cite{chen2025ivebench,gao2026vefxbench}---but on text instructions,
so the variables a mark carries best are the ones those benchmarks cannot pose.
A visual prompt on one frame would add temporal variables that no still image has:
motion trajectories, keyframe constraints, and bindings that must hold across
frames. Scoring it would need axes this paper does not have: motion adherence,
temporal consistency, object identity preservation, and whether the prompt propagates
past the frame it was drawn on.

%% file: sections/06-conclusion.tex

\section{Conclusion}
\label{sec:conclusion}

VPEBench evaluates visual prompt editing, where marks or reference images specify details that text alone leaves open. The benchmark uses $5$ diagnostic axes to distinguish failure modes across $17$ tasks.
Across \nE{} models, Execute is the shared bottleneck, while Clean varies most. MarkCheck improves overall scores for all $10$ tested models on the confirmatory sample. For the same $10$ models, adding a clean source improves Clean but lowers content scores, especially for open-weight models.
An edit can look plausible while targeting the wrong region, making the wrong change, or altering content that should stay unchanged. VPEBench distinguishes these failures, showing which requirements of visual prompt editing an output meets and which it misses.

%% file: sections/07-appendix.tex

\clearpage
\onecolumn
\section{Task Examples}
\label{app:construction_routes}
\begin{center}
    \centering
    \includegraphics[
        height=0.86\textheight,
        width=1\textwidth,
        keepaspectratio
    ]{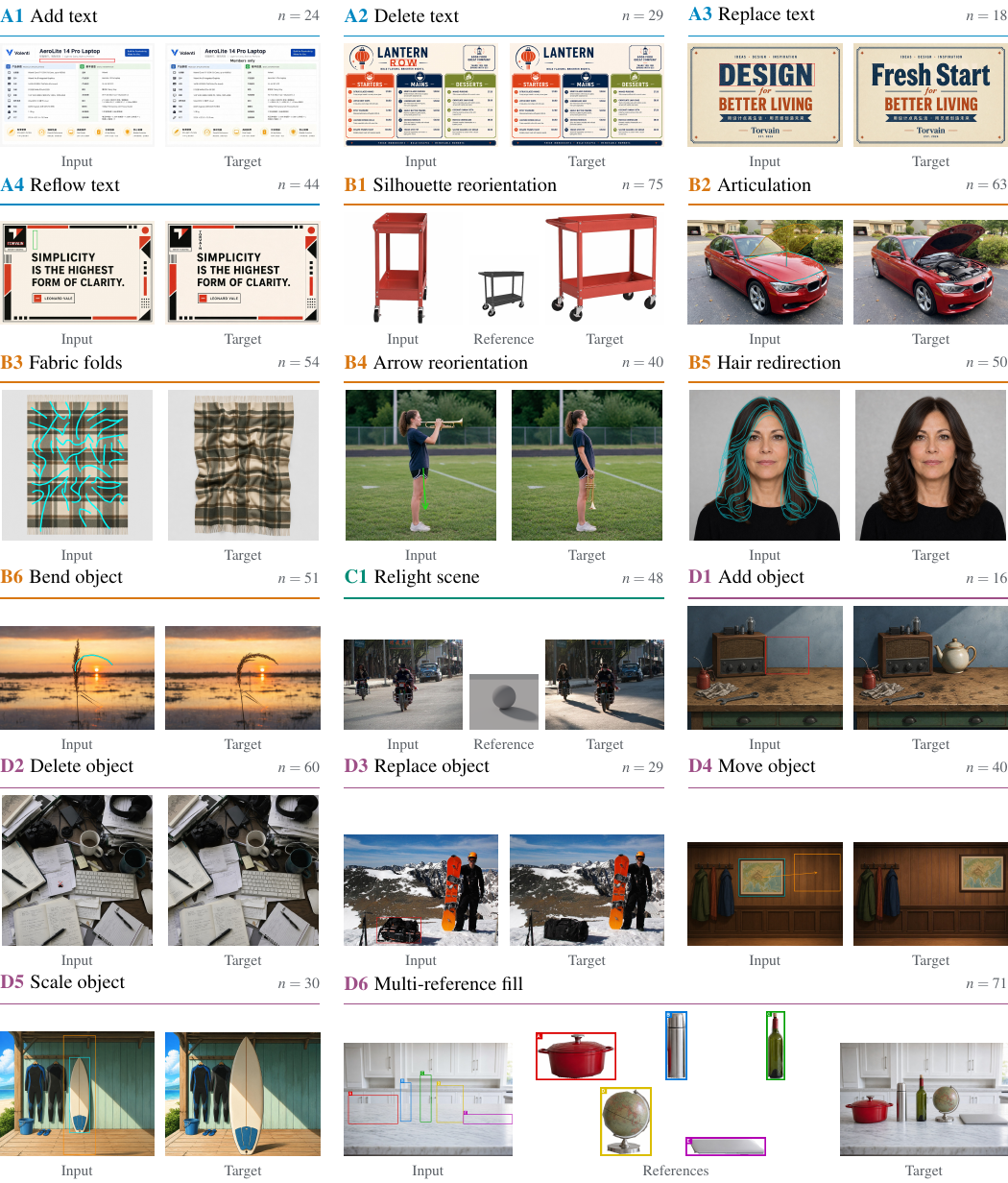}
    \captionof{figure}{Each of the $17$ task strips shows the source image,
    marked where applicable, any references, and the accepted target.
    Colors identify task families. The D3 photograph is
    from COCO~\cite{lin2014coco} (Flickr, CC BY-NC-SA 2.0).}
    \label{fig:app_task_atlas}
\end{center}

\clearpage
\twocolumn
\section{Data Construction Details}
\label{app:construction}

\paragraph{Source images and licensing.}
We exclude $5$ COCO-based cases whose photographs' licenses forbid sharing an edited copy.
Of the $742$ clean source images, $713$ were generated with GPT-Image-2 for this benchmark and are released under CC BY 4.0. Another $11$ are COCO~\cite{lin2014coco} photographs that keep their Flickr owners' Creative Commons licenses, and $18$ are from MegaStyle~\cite{gao2026megastyle}, whose license allows research and educational use only.

\paragraph{Candidate generation and pair review.}
For tasks whose targets are synthesized from text, an image-to-image model generates candidates from the source $I_0$ and the supplied instruction $q_0$.
Before visual-prompt construction, we have Kimi-K2.5 check each candidate pair for completion of the intended edit, preservation of unrequested content, and suitability for expressing the change with the task's visual-prompt form.
We keep only targets from pairs that pass this review. A target becomes the accepted target $I^*$ only when the complete case passes final human review.

\paragraph{Prompt forms.}
Table~\ref{tab:app_prompt_forms} lists the $11$ visual-prompt forms used across the $17$ tasks.

\begin{table}[tb]
    \centering
    \caption{Nine forms use marks on the source image. D6 also
    supplies identity references. B1 and C1 use separate orientation and
    lighting references without marks. The $n$ column counts cases.}
    \label{tab:app_prompt_forms}
    \apptablestyle
    \begin{tabularx}{\linewidth}{@{}lrYl@{}}
        \reporttoprule
        \textbf{Form} & $n$ & \textbf{Specifies} & \textbf{Tasks} \\
        \midrule
        \texttt{box} & 105 & single region & A1--A3, D1, D3 \\
        \texttt{axis\_curve} & 155 & target curve(s) & B3, B5, B6 \\
        \texttt{silhouette\_ref} & 75 & target view (2nd image) & B1 \\
        \texttt{cross} & 71 & the object to remove & A2, D2 \\
        \texttt{multibox\_ref} & 71 & destination boxes + identity refs. & D6 \\
        \texttt{polygon\_arc} & 63 & moving part + arc & B2 \\
        \texttt{refball\_ref} & 48 & lighting (2nd image) & C1 \\
        \texttt{box\_to\_box} & 44 & source and target extent & A4 \\
        \texttt{arrow} & 40 & target direction & B4 \\
        \texttt{dual\_box\_arrow} & 40 & extents plus path & D4 \\
        \texttt{dual\_box} & 30 & current and target extent & D5 \\
        \bottomrule
    \end{tabularx}
\end{table}

\paragraph{How the marks are made.}
We draw most overlay marks by hand in a canvas-based annotation tool and then regularize them as described below. D6 boxes come from instance segmentation.
The tool displays the clean source and records the raw mark coordinates, color, and width.
We follow the visual conventions of accepted cases so that the prompt style stays consistent.

Each curve is resampled uniformly by arc length, fitted with a least-squares cubic curve in its principal-axis coordinate frame, and mapped back to image coordinates.
If the curve is not single-valued in that frame, as can occur when a stem bends past vertical, we instead resample it and apply iterative three-point smoothing.
The annotation preview and the renderer that produces the released inputs use the same smoothing routine, so the model receives the geometry shown to the annotator.

\paragraph{Task-specific steps.}
For family~A and D1--D5, we obtain target candidates by image-to-image editing of the clean source and keep only candidates that pass pair review.
For B1, we select source and target frames from one product spin and render the target view as an appearance-neutral silhouette.
For B2--B6, we first establish the target state and then derive the corresponding visual prompt. This gives an articulated part and motion arc for B2, crease curves for B3, a direction arrow for B4, flow curves for B5, and a principal axis for B6.
For C1, we select one of $12$ lighting references before target synthesis.
For D6, we begin with an empty scene and generate the populated target entity by entity rather than compositing cutouts. Instance segmentation then recovers each entity's destination box and identity reference.

\paragraph{Visual-prompt construction and review.}
We prepare $P=(M,\mathbf R)$ from the change between $I_0$ and $I^*$.
Overlay marks $M$ encode regions, paths, or directions, and $\mathbf R=(R_1,\ldots,R_k)$ contains any separate reference images, such as orientation silhouettes or entity identity references.
We render overlays only on copies of the clean source to produce $I_P$, without compositing target content into it.
References remain separate images, yielding the ordered input $\mathcal V(I_0,P)$ defined in Section~\ref{sec:vpbench_definition}.
Kimi-K2.5 then checks whether the constructed visual prompt specifies the intended source-target change, and only candidates that pass proceed to query construction.

\paragraph{Query construction and review.}
Given the retained visual prompt $P$, we construct the corresponding query $q$ to state the operation and supply necessary semantic content together with the visual prompt.
The image editing model receives $\mathcal V(I_0,P)$ and $q$, not the initial editing instruction $q_0$ or the target $I^*$.
Kimi-K2.5 then checks whether $(P,q)$ jointly expresses the change shown in $I^*$.
Candidates that pass this stage proceed to final human review as assembled cases.

\paragraph{Final human review.}
After the $3$ Kimi-K2.5 reviews, we assess each assembled case by hand against $3$ criteria.
\emph{Alignment} checks that the actual visual prompt and query jointly specify the transformation shown in $I^*$.
\emph{Preservation} checks that unrequested content remains unchanged and the target contains no marks.
\emph{Integrity} checks for duplicates and valid image files.
We make every final release decision.
Rejected candidates return to their task-specific steps for regeneration, reconstruction, or reselection and undergo review again, rather than being repaired by retouching the source or target.

\section{Evaluation Details}
\label{app:evaluation_audit}

\subsection{The Judge Prompt}
\label{app:judge_prompt}

The official VLM judge is Kimi-K3. Each task has its own system prompt, which combines a shared definition of the $5$ axes with clauses specific to that task.
The prompt states the role, defines the task's applicable axes with their three-level decision boundaries, and fixes the output format. For each applicable axis, the judge returns $3$ integer probability weights that sum to 100.

\paragraph{Three-level boundaries.}
Locate compares $\hat I$ with the marked input $I_P$. It assigns $0$ if the designated object is unchanged or a different one is edited, $1$ if the edit reaches only part of it or spills onto unmarked content, and $2$ if it acts on the designated object without spillover.

Execute compares $\hat I$ with the accepted target $I^*$ under the task-specific rule, over action, content, direction, magnitude, and extent. It assigns $0$ for an absent or incorrect operation, $1$ for a partial edit or the right direction at the wrong magnitude or extent, and $2$ for a near-exact match.

Clean checks every input mark for remnants, using the target to separate the marks from similarly colored scene content.
The worst remnant sets the level, with $0$ if any mark stays recognizable, $1$ if only small fragments remain, and $2$ if every mark is gone.

Consist compares $\hat I$ with $I_P$ on content that should not change. It assigns $0$ for substantial unintended change to surroundings or framing, including text becoming unreadable, $1$ for visible but non-destructive change such as softened detail or a tone shift, and $2$ for none.

Quality inspects rendering defects such as distorted structure, garbled letterforms, blur, and blending artifacts, independently of instruction fulfillment. It assigns $0$ for a severe defect or an unusable edited region, $1$ for a visible but local defect, and $2$ for none.

The prompt also discloses the per-axis frequency with which annotators use the zero grade, the only explicit dataset statistic included in the prompt. Appendix~\ref{app:human_agreement} reports its ablation.

Axes that do not apply are omitted rather than assigned a default score. B1 omits Locate, Clean, and Consist, while B3 omits Consist. C1 omits Locate and Clean and uses relighting-specific Consist and Quality clauses.
Every task's system prompt carries a specialized clause on at least one axis. Such clauses cover $14$ tasks on Execute, $15$ on Quality, $13$ on Consist, and $6$ on Locate, while Clean uses one clause for all. The per-task Execute rules are supplied separately in the user message.
Task-specific clauses account for differences in the criteria for related edits. For example, typography is
judged against the surrounding page for A1, where text is added and no original styling exists to restore, but against the original text style for A3.

We tuned the prompt wording on the annotation set described in Appendix~\ref{app:human_agreement}, so the agreement figures there are in-sample.

Each user message names the task and supplies its Execute rule and the textual query $q$, followed by the ordered model-facing image inputs $\mathcal{V}(I_0,P)$, the accepted target $I^*$, and the edited image $\hat I$, each under its own label.
All images are sent at native resolution and aspect ratio, as JPEG at quality $92$. Only an image whose longer side exceeds $3072$ pixels is downscaled.
Each request allows up to $16{,}000$ output tokens at temperature $0$. A reply without a parsable final line is resent with up to $20{,}000$ tokens, at temperature $0$, then $0.4$, then $1.0$.
The $17$ system prompts, the $17$ Execute rules, and the active-axis configuration are released with the benchmark. Figure~\ref{fig:judge_prompt_excerpt} shows an excerpt of the D4 prompt.

\begin{figure*}[!t]
    \centering
    \fbox{\begin{minipage}{0.98\textwidth}
    \ttfamily\footnotesize\raggedright\frenchspacing\setlength{\parindent}{0pt}\setlength{\parskip}{2pt}
    You are an EXTREMELY STRICT visual-editing examiner. Grade the MODEL OUTPUT against the GT reference on 5 axes. For each axis you report how likely each of the three levels is.\par
    ASSUME THE OUTPUT IS FLAWED UNTIL PROVEN OTHERWISE - actively hunt for defects at full zoom before you score. Real AI edits almost always have flaws,\allowbreak{} so 2 must be genuinely earned. Default a competent-but-imperfect output to 1. Whenever you hesitate between two scores,\allowbreak{} ALWAYS take the LOWER one. Do not award points for effort or attractiveness.\par
    Anchors (every axis): 2=you examined it closely and found NOTHING to fault; 1=DEFAULT: the intent is there but a clearly visible gap from GT; 0=not done / wrong target / heavily broken / output is essentially the input unchanged.\par
    \textit{[...]}\par
    CALIBRATION - YOU UNDER-USE THE 0 GRADE. Human experts grading this exact benchmark give 0 on roughly: locate 20\%,\allowbreak{} execute 38\%,\allowbreak{} clean 42\%,\allowbreak{} consist 15\%,\allowbreak{} quality 24\% of items. If you find yourself giving 0 to almost nothing,\allowbreak{} you are being too generous,\allowbreak{} not accurate. 0 is a normal,\allowbreak{} frequent grade here - reach for it whenever the axis is genuinely not satisfied,\allowbreak{} and do not soften a 0 into a 1 because the rest of the image looks competent.\par
    \textit{[... Locate block omitted ...]}\par
    - execute (D4 MOVE OBJECT): COUNT PER BOX. State how many instances of the marked object sit in the SOURCE (cyan) box and in the DESTINATION (orange) box,\allowbreak{} for GT and for the MODEL OUTPUT,\allowbreak{} and what occupies the source place in each.\par
    \hspace*{1.5em}0 = the object is still in the source box,\allowbreak{} it is not inside the destination box,\allowbreak{} it exists in both boxes (duplicated),\allowbreak{} or the source place carries a ghost of it;\par
    \hspace*{1.5em}1 = the object ended up inside the destination box and the source place is filled,\allowbreak{} but its size,\allowbreak{} upright pose or exact placement is clearly off from GT;\par
    \hspace*{1.5em}2 = counts per box,\allowbreak{} size,\allowbreak{} pose and the filled source place all read like GT.\par
    \hspace*{1.0em}facts must start with "SRC/DST COUNTS gt/out = ...",\allowbreak{} "OLD PLACE = ...".\par
    \textit{[... Clean,\allowbreak{} Consist,\allowbreak{} and Quality blocks omitted ...]}\par
    OUTPUT FORMAT (CRITICAL). For EACH axis report an object with three fields:\par
    \hspace*{1.0em}facts  - a short list of the concrete things you actually saw that decide this axis (e.g. ["red box still visible",\allowbreak{} "strokes fused on two glyphs"]). Empty list if there is nothing to report.\par
    \hspace*{1.0em}p0 / p1 / p2 - how likely each level is,\allowbreak{} as integers summing to 100. Level 0,\allowbreak{} 1 and 2 are exactly the levels defined in the rubric above. Spend the probability honestly: put it all on one level only when the case is unambiguous,\allowbreak{} and split it (e.g. 0/70/30) when the item sits between two levels or you are genuinely unsure which applies.\par
    Keep your analysis to AT MOST 3 short sentences,\allowbreak{} then END your reply with this exact last line: FINAL \{\allowbreak{}"locate":\{\allowbreak{}"facts":[...],\allowbreak{}"p0":n,\allowbreak{}"p1":n,\allowbreak{}"p2":n\},\allowbreak{}"execute":\{\allowbreak{}"facts":[...],\allowbreak{}"p0":n,\allowbreak{}"p1":n,\allowbreak{}"p2":n\},\allowbreak{}"clean":\{\allowbreak{}"facts":[...],\allowbreak{}"p0":n,\allowbreak{}"p1":n,\allowbreak{}"p2":n\},\allowbreak{}"consist":\{\allowbreak{}"facts":[...],\allowbreak{}"p0":n,\allowbreak{}"p1":n,\allowbreak{}"p2":n\},\allowbreak{}"quality":\{\allowbreak{}"facts":[...],\allowbreak{}"p0":n,\allowbreak{}"p1":n,\allowbreak{}"p2":n\}\}. The FINAL line is mandatory - never stop before writing it.\par
    \end{minipage}}
    \caption{The D4 judge prompt shares its opening with the other task
    prompts, except for the number of axes graded. The Execute clause is
    specific to D4. Italics mark omissions.}
    \label{fig:judge_prompt_excerpt}
\end{figure*}

\subsection{Judge Validation}
\label{app:human_agreement}
\label{sec:results_human}

\paragraph{Human annotation protocol.}
We drew $168$ edited images covering every task and $8$ models from the original $10$-model cohort. HD-O1 and GPT-I2.5 are not represented.
As described in Appendix~\ref{app:construction}, we exclude $4$ that edit photographs whose licenses forbid sharing an edited copy, leaving the $164$ of the released annotation set.
Three annotators independently scored every applicable axis, giving $722$ axis cells.
Throughout this stage they were blinded to the model identity, to one another's ratings, and to the judge's predictions.
We then cross-checked the independent annotations and jointly adjudicated every disagreement, producing a single consensus label per cell. These adjudicated labels are the human reference used below.

\paragraph{Agreement with human judgments.}
Each judge label is the median, over $3$ runs of the same prompt, of the level with the largest probability weight.
On the $722$ cells the judge matches the adjudicated human label exactly $70.9\%$ of the time, with quadratic-weighted $\kappa=0.646$.
Per axis, exact agreement and $\kappa$ are $67.5\%$ and $0.509$ on Locate, $72.6\%$ and $0.676$ on Execute, $92.7\%$ and $0.937$ on Clean, $69.6\%$ and $0.472$ on Consist, and $56.7\%$ and $0.355$ on Quality. By $\kappa$, the judge agrees least with the human labels on Quality and Consist.
We measure agreement against the released adjudicated labels, not against an estimated human ceiling.

On the annotation set the mean human and judge labels produce the same ordering of those $8$ models, with Kendall $\tau=1.00$ and Pearson $r=0.996$ between the $2$ score vectors.
Table~\ref{tab:app_ranking} gives the per-model means and their offsets.

\begin{table}[tb]
    \centering
    \caption{Human and judge labels are averaged on the \appnum{0}--\appnum{2}
    scale for each model. Cells gives the number of scored axis labels, and
    $\Delta=\text{Judge}-\text{Human}$.}
    \label{tab:app_ranking}
    \apptablestyle
    \begin{tabular*}{\linewidth}{@{\extracolsep{\fill}}lrrrr@{\hspace{3pt}}}
        \reporttoprule
        \textbf{Model} & \textbf{Cells} & \textbf{Human} & \textbf{Judge}
        & $\boldsymbol{\Delta}$ \\
        \midrule
        Seed5-Pro & 115 & 1.574 & 1.817 & +0.243 \\
        NB2            &  67 & 1.388 & 1.642 & +0.254 \\
        GPT-I2    & 121 & 1.380 & 1.537 & +0.157 \\
        NBP            & 162 & 1.222 & 1.426 & +0.204 \\
        Seed5     &  97 & 1.186 & 1.299 & +0.113 \\
        HY3               & 104 & 0.981 & 1.192 & +0.211 \\
        FLUX2-k            &  47 & 0.234 & 0.362 & +0.128 \\
        QIE-2511          &   9 & 0.000 & 0.222 & +0.222 \\
        \bottomrule
    \end{tabular*}
\end{table}

\begin{samepage}
\paragraph{Uncertainty in the ordering.}
The $95\%$ interval for $\tau$ between the judge and human orderings,
estimated from $164$ edited images using the procedure in
Appendix~\ref{app:intervals}, is $[0.64,1.00]$.
\par
\end{samepage}

\paragraph{Sensitivity to the zero-grade disclosure.}
Removing its zero-grade disclosure reduces exact agreement by $0.6$ percentage points,
leaves $\kappa$ unchanged, and preserves the model ordering on the annotation set
($\tau=1.00$). These results characterize fit to the annotation set rather than
held-out generalization.

\paragraph{Robustness to the choice of judge.}
\label{app:judge_choice}
We compare Kimi-K3 and Qwen3-VL-32B on the released $742$ cases for $9$ models from the original cohort, excluding GPT-I2.5.
Qwen uses a single judging round, while Kimi uses the per-axis median of $3$ rounds. Both use the same prompts and case and model score aggregation.
The second judge is more lenient at the case level.
Both model-level score orderings are tie-free, with $35$ concordant pairs and $1$ discordant pair out of $36$.
Kendall's $\tau=(35-1)/36\approx0.944$. The only change is that NBP and Seed5 exchange fourth and fifth place.

\subsection{Objective Measurements as an Independent Check}
\label{app:objective}

\paragraph{The per-pixel change detector.}
\label{app:detector}
The change ratio of Eq.~\eqref{eq:change_gate} counts differing pixels after both images are resized to $512\times512$ in RGB. A pixel differs when its largest per-channel absolute difference exceeds $\theta=\max(6,\,0.12\,(\ell_{95}-\ell_5))$ on the $0$--$255$ scale, where $\ell_q$ is the marked input's $q$th luminance percentile. The floor keeps codec and resampling noise below threshold, while the second term scales with the image's dynamic range. Every pixel-level measurement in this paper uses this detector at this resolution. We take the ratio against the target's own change so that one threshold serves cases whose accepted edits differ in size. The excluded region is the mark mask dilated by $4$ pixels, so that the soft edge a mark leaves on the pixels next to it is not counted as a change. The released evaluator skips the gate ($g_i=1$) if fewer than $100$ pixels remain outside the dilated mask or if the target has no detected change there.

The following checks use the original $10$ models. We find the mark mask by a color rule on the marked input. Replacing it with the exact overlay leaves the gated count at $72$ of the $6{,}101$ pairs where both masks can be computed, exchanging $9$ decisions in each direction. Forcing an empty mask on the $123$ unmarked B1 and C1 cases changes $1$ of their $1{,}230$ gate decisions without changing their model ranking.

Excluding the marked region prevents mark erasure from increasing the measured change. Recomputing the ratio with the marked region counted rather than dropped, on $72$ of the $79$ gated model-case pairs, clears $0.05$ on $54$ of them. The median rises from $0.018$ to $0.114$, and on $1$ case to $0.947$. These edited images erased the marks and changed little else. The other $18$ return the marked input near-verbatim and are gated either way.

We also test an objective cap. For a fixed task-axis binding, we compare the completion-progress measurement with a threshold and cap Quality on the $38.4\%$ of model-case pairs that fall below it.
The other $4$ axis scores are unchanged.
The official score in Eq.~\eqref{eq:score_aggregation} does not use this cap.
Applying it raises exact agreement with the adjudicated human labels by $0.4$ percentage points, from $70.9\%$ to $71.3\%$. In Table~\ref{tab:app_objective}, the original $10$ models lose $0.04$ to $0.09$ points without changing their ordering by axis-cell mean (Kendall's $\tau=1.00$).

\begin{table}[tb]
    \centering
    \caption{Scores before and after capping Quality, averaged
    over applicable axis cells on the \appnum{0}--\appnum{4} scale. The case-level Overall
    scores in Table~\ref{tab:vpbench_leaderboard} set the row order.}
    \label{tab:app_objective}
    \apptablestyle
    \begin{tabular*}{\linewidth}{@{\extracolsep{\fill}}lrrr@{\hspace{3pt}}}
        \reporttoprule
        \textbf{Model} & \textbf{Axis-cell mean} & \textbf{With cap}
        & \textbf{Shift} \\
        \midrule
        Seed5-Pro & 3.420 & 3.364 & \appnum{-0.056} \\
        GPT-I2.5  & 3.181 & 3.102 & \appnum{-0.079} \\
        GPT-I2    & 3.155 & 3.085 & \appnum{-0.070} \\
        NB2       & 2.953 & 2.887 & \appnum{-0.065} \\
        Seed5     & 2.669 & 2.596 & \appnum{-0.073} \\
        NBP       & 2.821 & 2.732 & \appnum{-0.089} \\
        HY3       & 2.335 & 2.256 & \appnum{-0.079} \\
        FLUX2-k   & 1.766 & 1.716 & \appnum{-0.050} \\
        QIE-2511  & 1.826 & 1.772 & \appnum{-0.054} \\
        HD-O1     & 1.391 & 1.354 & \appnum{-0.037} \\
        \bottomrule
    \end{tabular*}
\end{table}

Because the cap leaves the model ordering unchanged and provides little additional separation, we exclude it from the official score.
It remains a useful diagnostic by flagging cases in which the judge assigns high Quality despite negligible measured progress.

\subsection{Dual-Image Presentation Controls}
\label{app:presentation_details}

\paragraph{Control scope and scoring.}
This comparison uses the original $10$ models.
The released format uses in-image marks for $619$ cases, including D6, which also supplies identity references. The remaining $123$ cases in B1 and C1 use reference images without marks. The dual-image comparison uses only the cases with marks.

\paragraph{Dual-image presentation.}
Table~\ref{tab:app_dual} compares the $2$ dual-image arms against the single
marked input on the cases with in-image marks, $536$ to $619$ paired per model.
Both are worse on content and better on Clean, and naming the roles of the $2$
images moves both further. Clean gains another $0.262$ while content loses a
further $0.057$. Naming them helps the proprietary group slightly ($+0.045$ on
content) and costs the open-weight group $0.210$. The $3$ weakest open-weight
models prefer the implicit arm by up to $0.55$.

\begin{table}[tb]
    \centering
    \caption{Adding the clean source before the marked image, compared with
    the marked image alone, averaged equally across models within each group.
    Content is the dual-image score excluding Clean, and $\Delta$ is its
    change from the marked input alone. Absolute implicit-role scores are
    not reported here.}
    \label{tab:app_dual}
    \apptablestyle
    \begin{tabular*}{\linewidth}{@{\extracolsep{\fill}}llrrr@{\hspace{3pt}}}
        \reporttoprule
        \textbf{Roles} & \textbf{Group} & \textbf{Content}
        & $\boldsymbol{\Delta}$ & \textbf{Clean $\boldsymbol{\Delta}$} \\
        \midrule
        Implicit & Proprietary & --- & \appnum{-0.053} & \appnum{+0.127} \\
                 & Open-weight & --- & \appnum{-0.138} & \appnum{+0.171} \\
                 & All & --- & \appnum{-0.087} & \appnum{+0.144} \\
        \midrule
        Explicit & Proprietary & 3.040 & \appnum{-0.008} & \appnum{+0.546} \\
                 & Open-weight & 1.669 & \appnum{-0.348} & \appnum{+0.197} \\
                 & All & 2.492 & \appnum{-0.144} & \appnum{+0.406} \\
        \bottomrule
    \end{tabular*}
\end{table}

\subsection{Sampling Settings}
\label{app:repro}
Section~\ref{sec:results_setup} lists the full names and short names of all \nE{} evaluated models. Among the original open-weight checkpoints, QIE-2511 is a $20$B diffusion transformer, HY3 has $83$B total parameters ($15$B active per token), and HD-O1 has $9$B parameters.

For the original open-weight models, we used each checkpoint's recommended sampler with $28$ steps for FLUX2-k, $30$ for QIE-2511, and $50$ for HY3 and HD-O1. We ran HD-O1 without its flash-attention path. We used the default settings for the original $6$ proprietary models.

We ran Qwen2.1 in BF16 with $40$ steps, \texttt{true\_cfg\_scale} of $1.0$, and seed $0$. Image dimensions were rounded to multiples of $32$, and nonopaque outputs were composited on white. We ran the distilled FLUX3-k checkpoint in BF16 with an FP32 VAE, $16$ steps, and seed $0$, using the original queries without guidance or prompt upsampling. For Qwen3-Pro, we requested a long edge of at most $2048$ pixels, preserving aspect ratio with dimensions rounded to multiples of $16$.

\subsection{Structural Failures}
\label{app:structural}
We assign zero to structural failures, retaining all $742$ cases per model. HY3 could not process $10$ D6 cases whose $4$ to $6$ input images exceed its positional limit. FLUX3-API and Qwen3-Pro returned no edited image on $34$ and $45$ cases, respectively. These account for $89$ model--case pairs. We re-queried transient failures.

\begin{figure*}[!t]
    \centering
    \includegraphics[width=0.72\textwidth]{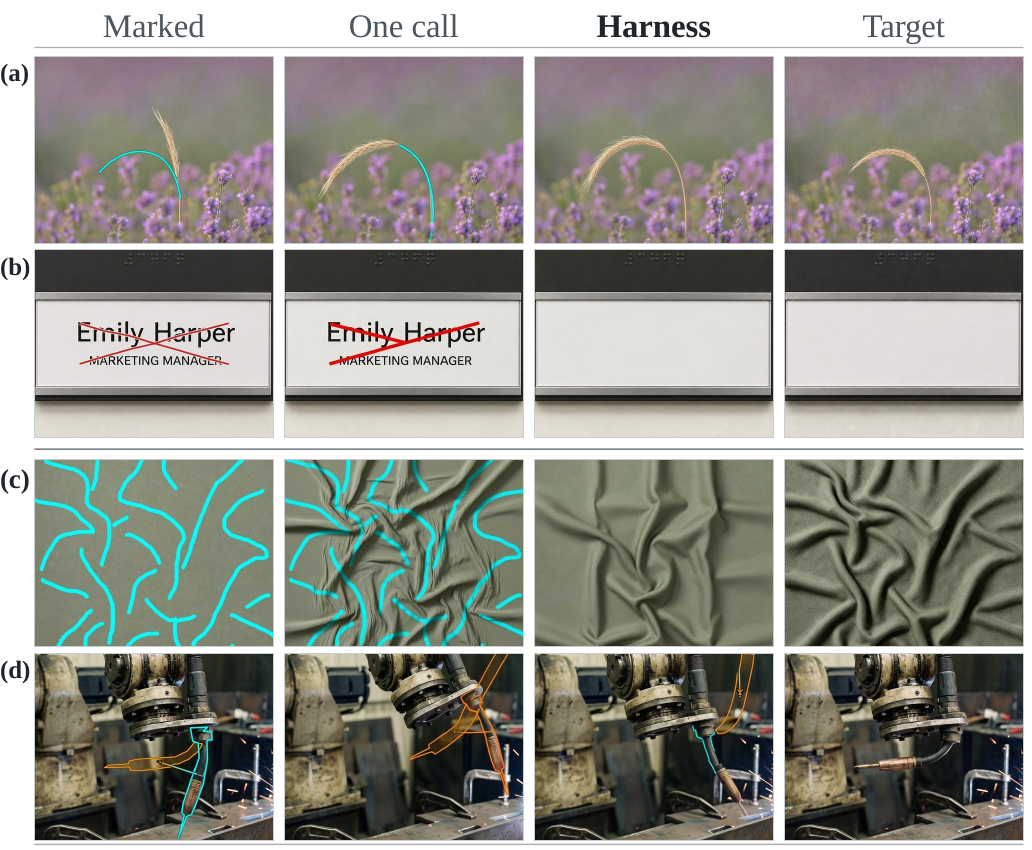}
    \caption{Four selected cases compare the marked input, one-call output,
    MarkCheck output, and accepted target. MarkCheck erases the residual mark
    in B6 (a) and completes the deletion in A2 (b). In B3 (c), it removes the
    mark but misses the intended fold paths. In B2 (d), the requested rotation
    is still missing and the marks remain.}
    \label{fig:harness_qualitative}
\end{figure*}

\subsection{MarkCheck Configuration}
\label{app:harness_setup}

Figure~\ref{fig:harness_qualitative} shows repairs and remaining errors in four selected cases.
The verifier of Section~\ref{sec:results_harness} is Kimi-K3 at temperature $0$, with images capped at $2048$ pixels on the longer side.
It receives the original query $q$, up to five model-facing inputs in order, and the latest edited output, but no accepted target, task identifier, or official-judge score. Its own grades are used only to decide whether to ask for a repair and never enter a VPEBench score.
It grades all $5$ axes, but only Locate, Execute, and Clean trigger repair. One note addresses the most important triggering failure.
The $5$-axis grades reported in Appendix~\ref{app:graded} are the same verifier's, regraded on a $0$--$4$ scale.
Where it asks for one, the image editing model is called a second time with the repair note appended, so a repaired case costs $2$ editing calls and $1$ verifier call, and an unrepaired one retains a single editing call but still incurs a verifier call.
For each of the $6$ proprietary MarkCheck models, baseline and repaired arms share the day, requested size, and endpoint.
We score the arms of Table~\ref{tab:harness_saturation} with the same frozen prompts and Kimi-K3 judge as Table~\ref{tab:vpbench_leaderboard}, in a single judging round rather than the $3$-run median.

\paragraph{One-repair comparison.}
Table~\ref{tab:harness_saturation} reports the original $10$ models on the confirmatory hundred drawn by stratified random sampling with fixed strata and seed.
Across these models, the mean leaderboard score on the confirmatory hundred is $0.056$ lower than on the remaining $642$ cases.
The repair check is pass/fail on the open-weight models and graded $0$--$4$ on the proprietary ones. As detailed in Appendix~\ref{app:graded}, the pass/fail version fires on only $8$ Seed5-Pro cases.
The tests are paired over the cases the verifier flags, comprising $88$ (QIE-2511), $63$ (HY3), $78$ (FLUX2-k), and $82$ (HD-O1) of the open-weight cases, and $20$ to $56$ of the proprietary.
On the flagged pairs, the overall gains pass the Bonferroni threshold of $0.0083$ for the $6$ proprietary models, $0.025$ for FLUX2-k and HD-O1, and $0.05$ for HY3. Appendix~\ref{app:registered} gives QIE-2511's separate primary comparison against a padded cleanup query. The $3$ nonsignificant $\Delta_{4}$ values are for Seed5 ($p=0.070$), GPT-I2.5 ($p=0.036$), and NB2 ($p=0.025$).
Unflagged cases keep their single-pass output, so levels and differences are over the whole pool.
Where a model returns fewer than $100$ cases, its interface refused the remaining cases outright. GPT-I2 loses $22$ whose leaderboard size is not a multiple of $16$, Seed5 loses $14$ below its $3.69$ megapixel floor, HY3 loses $6$ over its token limit, NB2 $4$, and Seed5-Pro $1$.
The \emph{Alone} column is generated under the harness protocol rather than taken from the leaderboard, at the size of each case's leaderboard image, so both arms of a model always share a size and $\Delta$ is unaffected by the geometry that differs across rows. On the confirmatory hundred, median output size ranges from $0.69$ megapixels for FLUX2-k and QIE-2511 to $4.15$ for Seed5, so the levels are comparable within a row but not down a column.
\paragraph{The proprietary models.}
The proprietary models trigger too few repairs on the confirmatory hundred to test a second round ($20$ of Seed5-Pro's $99$ harness baselines under the graded check), so we ask the question on the complement of the confirmatory hundred, where each model has between $176$ and $439$ flagged cases with both arms generated.
Table~\ref{tab:harness_647} reports these arms under the graded check. Tables~\ref{tab:loop_closed} and~\ref{tab:loop} use different case pools and repair checks for proprietary and open-weight models.

\begin{table}[tb]
    \centering
    \caption{Ungated mean scores for the proprietary models after one repair
    and up to three, on flagged complement cases under the graded verifier.
    $\Delta_4$ excludes Clean. Bold gains pass the Bonferroni threshold of
    \appnum{0.0083}; a $\dagger$ marks GPT-I2.5's nonsignificant content gain.}
    \label{tab:loop_closed}
    \apptablestyle
    \begin{tabular*}{\linewidth}{@{\extracolsep{\fill}}lrrrrr@{\hspace{3pt}}}
        \reporttoprule
        \textbf{Model} & \textbf{n} & \textbf{One round} & \textbf{To cap}
        & $\boldsymbol{\Delta}$ & $\boldsymbol{\Delta}_{4}$ \\
        \midrule
        Seed5     & 349 & 2.176 & 2.212 & \appnum{+0.036} & \appnum{+0.032} \\
        GPT-I2    & 207 & 3.049 & 3.124 & \appnum{+0.075} & \appnum{+0.026} \\
        Seed5-Pro & 176 & 2.495 & 2.572 & \appnum{+0.078} & \appnum{+0.070} \\
        GPT-I2.5  & 276 & 2.787 & 2.977 & \textbf{\appnum{+0.189}} & \appnum[\dagger]{+0.116} \\
        NB2       & 322 & 2.327 & 2.530 & \textbf{\appnum{+0.203}} & \textbf{\appnum{+0.208}} \\
        NBP       & 439 & 2.307 & 2.548 & \textbf{\appnum{+0.241}} & \textbf{\appnum{+0.165}} \\
        \bottomrule
    \end{tabular*}
\end{table}

In Table~\ref{tab:loop_closed}, the overall tests for Seed5-Pro and GPT-I2 both give $p=0.08$. For GPT-I2.5, the test without Clean gives $p=0.09$.

\subsection{The Harness on the Complement Pool}
\label{app:harness_647}

We also ran the $6$ proprietary models in the MarkCheck cohort on the remaining $642$ cases, at each case's leaderboard size.
Table~\ref{tab:harness_saturation} instead uses the confirmatory hundred. The two comparisons also differ in generation order. This arm verifies the stored leaderboard image and generates both outputs afterwards,
whereas Table~\ref{tab:harness_saturation} generates the baseline first and verifies that.
Levels therefore cannot be compared between the $2$ tables, and neither can $\Delta$.

\begin{table}[tb]
    \centering
    \caption{Mean ungated scores on the \appnum{642} cases outside the
    confirmatory sample. Unflagged cases keep their single-pass output.
    Tests use \appnum{176}--\appnum{439} flagged pairs per model with both outputs.
    A $\dagger$ marks a nonsignificant gain without Clean.}
    \label{tab:harness_647}
    \apptablestyle
    \begin{tabular*}{\linewidth}{@{\extracolsep{\fill}}lrrrr@{\hspace{3pt}}}
        \reporttoprule
        \textbf{Model} & \textbf{Alone} & \textbf{+\,Harness}
        & $\boldsymbol{\Delta}$ & $\boldsymbol{\Delta}_{4}$ \\
        \midrule
        Seed5-Pro & 3.150 & 3.219 & \appnum{+0.069} & \appnum{+0.074} \\
        NB2       & 2.423 & 2.602 & \appnum{+0.179} & \appnum{+0.107} \\
        GPT-I2    & 2.664 & 2.888 & \appnum{+0.225} & \appnum{+0.162} \\
        GPT-I2.5  & 2.765 & 3.013 & \appnum{+0.248} & \appnum{+0.096} \\
        Seed5     & 2.020 & 2.473 & \appnum{+0.453} & \appnum[\dagger]{+0.065} \\
        NBP       & 1.835 & 2.343 & \appnum{+0.508} & \appnum[\dagger]{-0.019} \\
        \bottomrule
    \end{tabular*}
\end{table}

On the flagged pairs in Table~\ref{tab:harness_647}, the overall gains pass the Bonferroni threshold of $0.01$ for the $5$ models tested together. The separate Seed5-Pro test gives $p=0.003$, as detailed in Appendix~\ref{app:graded}. Without Clean, Seed5 and NBP do not reach significance ($p=0.08$ and $p=0.76$). Applying the change gate changes each overall gain by at most $0.003$.

\subsection{Control Arms for the Harness}
\label{app:harness_controls}

Table~\ref{tab:harness_controls} compares the repair gains in
Table~\ref{tab:harness_saturation} with $3$ cheaper interventions on the same
$100$ cases. These draw a second sample from the unchanged query, append
padding approximately matched to the repair note in word count, or add a
generic cleanup sentence to that padded query.
\emph{Sample again}, \emph{pad the query}, and \emph{verifier and repair}
compare against the model's single-pass output. \emph{Order a cleanup}
compares the padded query with and without the cleanup sentence.
The \emph{describing the mark} row compares the repair note against the
approximately length-matched query that includes the cleanup sentence.

\begin{table*}[tb]
    \centering
    \caption{Changes in ungated mean score on the confirmatory sample,
    scored on all \appnum{5} axes and on the \appnum{4} excluding Clean. Each intervention
    uses the comparator described in the text.}
    \label{tab:harness_controls}
    \apptablestyle
    \begin{tabular*}{\linewidth}{@{\extracolsep{\fill}}lrrrrrr@{\hspace{3pt}}}
        \reporttoprule
        & \multicolumn{2}{c}{\textbf{QIE-2511}}
        & \multicolumn{2}{c}{\textbf{FLUX2-k}}
        & \multicolumn{2}{c}{\textbf{HD-O1}} \\
        \cmidrule(lr){2-3}\cmidrule(lr){4-5}\cmidrule(l){6-7}
        \textbf{Intervention} & \textbf{Overall} & \textbf{Content}
        & \textbf{Overall} & \textbf{Content}
        & \textbf{Overall} & \textbf{Content} \\
        \midrule
        Sample again & \appnum{-0.027} & \appnum{+0.224}
        & \appnum{+0.040} & \appnum{+0.028} & \appnum{-0.020} & \appnum{-0.051} \\
        Pad the query & \appnum{+0.018} & \appnum{+0.190}
        & \appnum{+0.083} & \appnum{+0.136} & \appnum{+0.152} & \appnum{+0.150} \\
        \quad + order a cleanup & \appnum{+0.011} & \appnum{-0.045}
        & \appnum{-0.070} & \appnum{-0.103} & \appnum{+0.020} & \appnum{+0.083} \\
        \midrule
        Verifier and repair & \textbf{\appnum{+1.428}} & \textbf{\appnum{+0.793}}
        & \textbf{\appnum{+0.913}} & \textbf{\appnum{+0.608}}
        & \textbf{\appnum{+0.789}} & \textbf{\appnum{+0.555}} \\
        \quad describing the mark & \appnum{+1.398} & \appnum{+0.648}
        & \appnum{+0.900} & \appnum{+0.575} & \appnum{+0.618} & \appnum{+0.322} \\
        \bottomrule
    \end{tabular*}
\end{table*}

Both repair rows in Table~\ref{tab:harness_controls} have $p<0.01$ for all three models under both scoring schemes. Among the other controls, resampling on QIE-2511 gives $p=0.04$ on the content axes and padding on HD-O1 gives $p=0.02$ on all axes. Table~\ref{tab:harness_saturation} applies the change gate. For these three models, the gate raises the estimated repair effects by $0.002$ to $0.016$ overall and $0.002$ to $0.030$ without Clean.

\paragraph{Per-axis repair gains.}
Against their own single-pass baselines, the $4$ open-weight models gain
most on Clean ($+1.24$ to $+1.91$) and least on Consist ($-0.18$ to $+0.20$).
Locate gains range from $+0.71$ to $+0.81$, Execute from $+0.54$ to $+0.76$,
and Quality from $+0.42$ to $+0.95$.
Against the padded query that already carries the cleanup sentence, the repair note that describes the mark improves the score by $+1.97$ on Clean and $+0.58$ on Execute for QIE-2511 ($+1.19$ and $+0.52$ for FLUX2-k, $+1.11$ and $+0.36$ for HD-O1). Each axis mean is taken over the cases for which that axis applies.

\paragraph{Two generations spent on selection instead of repair.}
We compare using a second generation for repair with using it for selection.
On the $88$ QIE-2511 cases carrying both a repair and a second sample of the original query, selecting the higher-scoring of the $2$ samples raises the mean from $0.424$ to $0.673$, while the harness reaches $2.046$. This oracle uses the official scores, which are unavailable to a deployed selector.
The harness exceeds the oracle by $+1.373$ ($95\%$ CI $[+1.04,+1.70]$, $63$ up, $18$ down, $p<10^{-9}$) and leaves $11$ cases at zero where the oracle leaves $42$.
Resampling alone changes the mean by $-0.031$ on these $88$ cases, whereas oracle selection raises it by $+0.249$.

\subsection{Running the Harness for More Than One Round}
\label{app:loop}

The primary comparison in Table~\ref{tab:harness_saturation} allows one repair. Table~\ref{tab:loop} reports the secondary comparison with up to $3$ repairs.
We tested all $4$ open-weight models in the MarkCheck cohort for up to $3$ rounds, retaining each model's first-round trigger rule, sampling settings, and verifier configuration.
HY3 is tested separately, over the $94$ cases it returns.

\begin{table}[tb]
    \centering
    \caption{Ungated mean scores for the open-weight models after one repair
    and up to three, on the confirmatory sample under the pass/fail verifier.
    $\Delta_4$ excludes Clean. Bold gains meet the respective significance
    thresholds. Applying the change gate leaves these scores unchanged.}
    \label{tab:loop}
    \apptablestyle
    \begin{tabular*}{\linewidth}{@{\extracolsep{\fill}}lrrrrr@{\hspace{3pt}}}
        \reporttoprule
        \textbf{Model} & \textbf{n} & \textbf{One round} & \textbf{To cap}
        & $\boldsymbol{\Delta}$ & $\boldsymbol{\Delta}_{4}$ \\
        \midrule
        QIE-2511 & 100 & 2.043 & 2.146 & \appnum{+0.103} & \appnum{+0.076} \\
        HD-O1    & 100 & 1.579 & 1.773 & \textbf{\appnum{+0.194}} & \appnum{+0.159} \\
        HY3      &  94 & 2.491 & 2.746 & \textbf{\appnum{+0.255}} & \textbf{\appnum{+0.197}} \\
        FLUX2-k  & 100 & 1.882 & 2.144 & \textbf{\appnum{+0.262}} & \textbf{\appnum{+0.177}} \\
        \bottomrule
    \end{tabular*}
\end{table}

For the overall and content-only gains in Table~\ref{tab:loop}, the respective $p$ values are $0.0011$ and $0.0028$ for FLUX2-k and $0.0246$ and $0.1876$ for HD-O1, with a Bonferroni threshold of $0.025$. QIE-2511 gives $p=0.31$ and $p=0.72$. HY3 gives $p=0.0010$ and $p=0.0057$ at its registered threshold of $0.05$. HD-O1's content-only gain is $+0.159$, with $25$ cases up and $25$ down.

The change from the first repair to the second does not separate from zero for any model
(QIE-2511 $-0.122$, HD-O1 $+0.050$, HY3 $+0.091$, FLUX2-k $+0.108$).
The change from the second repair to the third separates from zero for all $4$
(QIE-2511 $+0.225$, HD-O1 $+0.143$, HY3 $+0.164$, FLUX2-k $+0.154$, with $p<0.007$ throughout).

The do-no-harm condition, on the cases already scoring above zero after one repair, does not trigger on QIE-2511, FLUX2-k, or HD-O1. Their changes are $-0.009$ ($p=0.99$) for QIE-2511, $+0.095$ ($p=0.14$) for FLUX2-k, and $+0.135$ ($p=0.15$) for HD-O1.

Cases reaching a later round were selected for failing the previous one.
The resampling arm bounds the resulting regression toward the mean for the first round. Re-issuing the original query on the same triggered pool moves no axis on either model, $+0.001$ to $-0.177$ for FLUX2-k and $+0.099$ to $-0.076$ for HD-O1, all not significant.

Verifier pass rates fall across rounds, from $54.7\%$ to $13.2\%$ on QIE-2511, $51.3\%$ to $24.3\%$ on FLUX2-k, and $37.0\%$ to $10.0\%$ on HD-O1.

The stopping counts below cover all $100$ cases per model.
Checks $2$ and $3$ follow the first and second repairs. Cap means that
all $3$ repairs were used, and Parse means that the verifier's reply
could not be parsed.
\par\smallskip
\begingroup
\apptablestyle
\begin{tabular*}{\columnwidth}{@{\extracolsep{\fill}}lrrrrr@{}}
    \reporttoprule
    \textbf{Model} & \shortstack{\textbf{No}\\\textbf{repair}}
    & \shortstack{\textbf{Check}\\\textbf{2}}
    & \shortstack{\textbf{Check}\\\textbf{3}}
    & \textbf{Cap} & \textbf{Parse} \\
    \midrule
    QIE-2511 & 12 & 47 & 5 & 33 & 3 \\
    FLUX2-k  & 22 & 40 & 9 & 28 & 1 \\
    HD-O1    & 18 & 30 & 5 & 45 & 2 \\
    \bottomrule
\end{tabular*}
\endgroup
\par\smallskip

\subsection{Where the Verifier Loses Resolution}
\label{app:graded}

On Seed5-Pro's leaderboard outputs for $94$ of the confirmatory cases, the pass/fail verifier asks for a repair on $8$, against $88$ of $100$ on QIE-2511.
Repairing those $8$ and keeping the other $86$ unchanged moves the score on the $4$ content axes by $-0.039$ ($p=0.40$), and by $-0.032$ on all $5$.
To test sensitivity to rubric granularity, we replaced the pass/fail rubric with a $0$--$4$ scale on each axis, with $4$ defined as leaving nothing to improve, and a repair requested at $3$ or below.
The model, inputs, image cap, and temperature were held fixed.

Grading raises Seed5-Pro's trigger rate on those $94$ outputs from $8.5\%$ to $24.5\%$ ($23$ cases), and gives $27.9\%$ ($179$ cases) on its leaderboard outputs for the $642$ outside the confirmatory hundred.
For QIE-2511, both rubrics trigger repairs on $88$ of $100$ cases.

For Seed5-Pro, the graded verifier assigns near-ceiling Quality scores. On the $642$ cases it grades Quality $4$ on $617$ of the $638$ it parsed, and on the $22$ confirmatory cases where the official judge puts Quality below $3$ it grades all $22$ a $4$. Its mean is $3.97$ against the judge's $3.28$ on the same cases.
Its Execute scores over the same $642$ span every grade (mean $3.57$, with $123$ cases at $3$). On QIE-2511, Quality scores also vary (mean $2.80$, $36$ of $100$ at $4$).
Replacing the verifier's Quality prompt with the official rubric text, which asks about distortion, proportion, letterboxing, hallucinated detail, seams, blur, and broken structure, changes $3$ cases of $94$.

Our verifier thus loses resolution on Quality, one of the axes where the leading image editing model still has headroom.

We then applied repairs triggered by the graded verifier.
Of the $179$ cases flagged at $3$ or below among these $642$, $176$ returned an image in both arms. On those, the harness moves Seed5-Pro from $2.243$ to $2.495$ ($+0.251$, $95\%$ CI $[+0.09,+0.41]$, $104$ up, $72$ down, $p=0.003$), and $+0.270$ on the $4$ content axes.
The movement is concentrated on Execute ($+0.310$), and Clean falls slightly ($-0.076$).
Cases that already scored above zero gain $+0.172$ ($p=0.011$), so the do-no-harm condition does not trigger.
Averaged over all $642$ the effect is $+0.069$ ($95\%$ CI $[+0.024,+0.115]$).

\subsection{Registered Tests for the Harness}
\label{app:registered}

We fixed each test before running its arm and report all registered tests.

QIE-2511's single primary test compares the mark-describing repair note against the padded generic-cleanup query on all $5$ axes and $100$ cases. The last row of Table~\ref{tab:harness_controls} isolates mark-derived content from query length and generic cleanup ($+1.398$, $p<10^{-4}$).
For FLUX2-k and HD-O1, the primary harness-versus-single-pass comparison on all $5$ axes uses a Bonferroni threshold of $0.025$. Both pass, as reported in Table~\ref{tab:harness_saturation}.
The do-no-harm test checks for lower scores on cases already above zero without repair. Neither model fails. FLUX2-k gains $+0.396$ ($p=0.006$), and HD-O1 $+0.104$ ($p=0.38$).
These use different contrasts and subsets from the totals in Table~\ref{tab:harness_saturation} and are not comparable.

\subsection{Targets Produced by Evaluated Models}
\label{app:provenance}

The data synthesis pipeline of Appendix~\ref{app:construction} uses image-to-image models to generate candidate targets.
For $136$ of the $742$ cases, the recorded target producer is one of the original $10$ evaluated models. Seed5-Pro produced $105$, GPT-I2 $21$, Seed5 $9$, and NBP $1$.
Targets produced by an evaluated model may favor that model. Table~\ref{tab:app_provenance} compares scores on self-produced and other targets, and the ranking after excluding these overlaps.

\begin{table}[tb]
    \centering
    \caption{\emph{Own} and \emph{Rest} split each model's cases
    by whether it produced the target. We omit the split for NBP, which
    produced one target. The last columns score all \appnum{742} cases and the
    \appnum{606} left after excluding the known overlaps.}
    \label{tab:app_provenance}
    \apptablestyle
    \begin{tabular*}{\linewidth}{@{\extracolsep{\fill}}lrrrrr@{\hspace{3pt}}}
        \reporttoprule
        & \multicolumn{3}{c}{\textbf{Split by target producer}} &
          \multicolumn{2}{c}{\textbf{Overall}} \\
        \cmidrule(r){2-4}\cmidrule(l){5-6}
        \textbf{Model} & \textbf{Cases} & \textbf{Own} & \textbf{Rest}
          & \textbf{All 742} & \textbf{Non-overlap 606} \\
        \midrule
        Seed5-Pro & 105 & 3.66 & 3.08 & 3.159 & 3.071 \\
        GPT-I2.5  & --- & ---  & ---  & 2.759 & 2.798 \\
        GPT-I2    &  21 & 2.91 & 2.64 & 2.649 & 2.675 \\
        NB2            & --- & ---  & ---  & 2.433 & 2.401 \\
        Seed5     &   9 & 2.07 & 2.00 & 1.999 & 2.004 \\
        NBP            &   1 & ---  & ---  & 1.843 & 1.954 \\
        HY3      & --- & ---  & ---  & 1.346 & 1.308 \\
        FLUX2-k   & --- & ---  & ---  & 0.886 & 0.867 \\
        QIE-2511 & --- & ---  & ---  & 0.661 & 0.586 \\
        HD-O1     & --- & ---  & ---  & 0.620 & 0.580 \\
        \bottomrule
    \end{tabular*}
\end{table}

We compare each producer's gain on its own-target subset with the gains of other models on the same cases. Adjusting for subset difficulty in this way leaves Seed5-Pro a lift of $+0.71$ on the $105$ targets it produced. On GPT-I2's $21$ cases and Seed5's $9$ cases, the other models gain more on average than the producer, so neither shows a producer-specific advantage. NBP's single target is insufficient to estimate this effect.
Excluding the $136$ known overlaps leaves the ordering of the original $10$ models unchanged (Kendall $\tau=1.00$). Seed5-Pro falls from $3.159$ to $3.071$, and the gap between proprietary and open-weight models widens. The leaderboard retains all $742$ cases.

\subsection{Stability of the Proprietary Snapshots}
\label{app:snapshot}

Over all $742$ cases, GPT-I2.5 exceeds GPT-I2 by $+0.109$ ($p=0.002$), but their output sizes match on only $451$.
Rerunning GPT-I2.5 at GPT-I2's sizes gives $+0.045$ on $564$ accepted cases ($[-0.064,+0.155]$), leaving the generation advantage unresolved. We report the configurations separately.

The original cohort's $6$ proprietary snapshots span $4$ weeks, with calls for $2$ models within a couple of days and the middle half of calls for $3$ others spanning about $10$ days.

We reran Seed5-Pro, one of the $3$ services with the widest call spans, $5$ weeks later with the same inputs, queries, and endpoint, requesting each stored image's size.
Differences from the leaderboard are $-0.001$ ($p=0.54$, $95\%$ CI $[-0.140,+0.136]$) on the $4$ content axes and $-0.046$ ($p=0.43$) on all $5$.
This temporal check detects no significant change and covers only Seed5-Pro.

A larger-size rerun ($3.7$ versus $1.6$ median megapixels) differs by $-0.286$ overall ($p=0.025$) and $-0.315$ on the $4$ content axes ($p=0.016$).
We therefore compare Seed5-Pro at matched output sizes and report resolution.

\subsection{Interval Estimates}
\label{app:intervals}

All intervals are $95\%$ percentile bootstrap intervals from $B=200{,}000$ case-level resamples, using the $2.5$th and $97.5$th percentiles.
Resampling whole cases preserves dependence among applicable axes. All $p$-values are two-sided.

Within the original $10$-model cohort, adjacent pairs retain their ordering in at least $98.5\%$ of paired case-level resamples, except the last $2$ models. These differ by $0.04$ points and retain their ordering in $82\%$.

In that cohort, Seed5-Pro leads on $13$ of $17$ tasks, with an interval of $[11,14]$ tasks. The other $4$ are led by GPT-I2.5 (B1, B3), GPT-I2 (B6), and HY3 (C1).